\documentclass[aps,twocolumn,superscriptaddress]{revtex4-2}
\usepackage[T1]{fontenc}
\usepackage{graphicx}
\usepackage{amssymb,amsmath}
\usepackage{dsfont}
\usepackage[colorlinks=true, citecolor={blue!80!black}, urlcolor={blue!80!black}, linkcolor = {blue!80!black}]{hyperref}
\usepackage{braket}
\usepackage{placeins}
\usepackage{tabularx}
\usepackage{siunitx}
\usepackage{physics}
\usepackage{mhchem}
\usepackage{xspace}
\usepackage{multirow}
\usepackage{pifont}
\usepackage{mathtools}

\AtBeginDocument{\RenewCommandCopy\qty\SI}

\usepackage{textcomp}

\makeatletter
\newcommand*{\addFileDependency}[1]{
\typeout{(#1)}
\@addtofilelist{#1}
\IfFileExists{#1}{}{\typeout{No file #1.}}
}\makeatother

\usepackage{xcolor}
\usepackage{soul}

\begin{document}

\title{Spin and spatial spectroscopy of an implanted antimony molecule in silicon}

\author{Sean Hsu}
\thanks{These authors contributed equally to this work}
\affiliation{School of Electrical Engineering and Telecommunications, UNSW Sydney, Sydney, NSW 2052, Australia}
\affiliation{ARC Centre of Excellence for Quantum Computer Performance and Integration (QPI)}

\author{Laura A. O'Neill}
\thanks{These authors contributed equally to this work}
\affiliation{School of Electrical Engineering and Telecommunications, UNSW Sydney, Sydney, NSW 2052, Australia}
\affiliation{ARC Centre of Excellence for Quantum Computer Performance and Integration (QPI)}

\author{Martin Nurizzo}
\thanks{These authors contributed equally to this work}
\affiliation{School of Electrical Engineering and Telecommunications, UNSW Sydney, Sydney, NSW 2052, Australia}

\author{Danielle Holmes}
\affiliation{School of Electrical Engineering and Telecommunications, UNSW Sydney, Sydney, NSW 2052, Australia}
\affiliation{ARC Centre of Excellence for Quantum Computer Performance and Integration (QPI)}

\author{Rocky Su}
\affiliation{School of Electrical Engineering and Telecommunications, UNSW Sydney, Sydney, NSW 2052, Australia}

\author{Mark R. van Blankenstein}
\affiliation{School of Electrical Engineering and Telecommunications, UNSW Sydney, Sydney, NSW 2052, Australia}
\affiliation{ARC Centre of Excellence for Quantum Computer Performance and Integration (QPI)}

\author{Benjamin Wilhelm}
\affiliation{School of Electrical Engineering and Telecommunications, UNSW Sydney, Sydney, NSW 2052, Australia}
\affiliation{ARC Centre of Excellence for Quantum Computer Performance and Integration (QPI)}

\author{Arjen Vaartjes}
\affiliation{School of Electrical Engineering and Telecommunications, UNSW Sydney, Sydney, NSW 2052, Australia}

\author{Xi Yu}
\affiliation{School of Electrical Engineering and Telecommunications, UNSW Sydney, Sydney, NSW 2052, Australia}

\author{Anders Kringh{\o}j}
\affiliation{School of Electrical Engineering and Telecommunications, UNSW Sydney, Sydney, NSW 2052, Australia}

\author{Alexander M. Jakob}
\affiliation{School of Physics, University of Melbourne, Melbourne, VIC 3010, Australia}

\author{Fay E. Hudson}
\affiliation{School of
Electrical Engineering and Telecommunications, UNSW Sydney, Sydney, NSW 2052, Australia}
\affiliation{Diraq Pty. Ltd., Sydney, NSW, Australia}

\author{Kohei M. Itoh}
\affiliation{School of Fundamental Science and Technology, Keio University, Kohoku-ku, Yokohama, Japan}

\author{Andrew S. Dzurak}
\affiliation{School of
Electrical Engineering and Telecommunications, UNSW Sydney, Sydney, NSW 2052, Australia}
\affiliation{Diraq Pty. Ltd., Sydney, NSW, Australia}

\author{David N. Jamieson}
\affiliation{School of Physics, University of Melbourne, Melbourne, VIC 3010, Australia}

\author{Andrea Morello}
\thanks{Corresponding author. E-mail: \url{a.morello@unsw.edu.au}}
\affiliation{School of Electrical Engineering and Telecommunications, UNSW Sydney, Sydney, NSW 2052, Australia}
\affiliation{ARC Centre of Excellence for Quantum Computer Performance and Integration (QPI)}

\date{\today}

\begin{abstract}
Quantum information processing requires exquisite control over the Hamiltonian of the physical systems encoding the information. For spin-based platforms, this means understanding in detail the location and the coupling between spins, at the near-atomic scale. Here, we introduce a system of two spin-$7/2$ antimony ($^{123}$Sb) nuclear qudits, coupled to a common electron, introduced in a silicon nanoelectronic device by implantation of Sb$_2^+$ molecule ions. Upon impacting the solid, the molecular bond breaks and the atoms come to rest with semi-independent straggling. Ion-solid interaction modelling predicts that atoms from the same Sb$_2^+$ molecular ion, implanted with an energy of 22 keV, will come to rest with a mean separation of a few nanometres. At this separation, the two atoms can share a hyperfine-coupled electron, allowing for geometric nuclear 2-qubit gates. We perform electron and nuclear spin resonance spectroscopy of this 128-dimensional spin system. Removing the electron reveals nuclear spin spectra with each transition made individually addressable by the electric quadrupole interaction, related to the local lattice strain. We fine-tune and validate a microscopic strain model that estimates the donors to be located on two iso-strain surfaces separated by a minimum of $2.3$~nm, consistent with the ion-stopping model. These results provide a new platform for near-term experiments in high-dimensional quantum information processing, together with accurate tools to model silicon quantum devices at the atomic scale.

\end{abstract}

\maketitle

\section{Introduction}

Semiconductor spins qubits \cite{burkard2023semiconductor} offer nanometre-scale footprints, compatibility with industrial manufacturing processes \cite{stuyck2024cmos}, and a wide range of operation modalities, which can be broadly classified as quantum-dot or atom-based spin systems. Quantum dots allow easy tunability and in-situ control of the Hamiltonian parameters, including the exchange interaction $J$ \cite{reed2016reduced,martins2016noise}, which enables multi-qubit logic operations. Atom-based qubits -- especially when using the nuclear spin degree of freedom -- provide exceptional coherence times \cite{muhonenStoringQuantumInformation2014}, high gate fidelities \cite{muhonen2015quantifying,thorvaldsonGroverAlgorithmFourqubit2025} and, of course, atomic-scale footprints. The main challenge with the atomic route is the local control of exchange interactions. It is extremely difficult to fabricate and align a `$J$-gate' between atoms separated by $\sim 20$~nm, as was proposed at the inception of the field \cite{kane1998silicon}. Instead, one can tune $J$ by tilting the potential of the atoms \cite{he2019two}, or keep $J$ constant and use frequency-selective microwave gates \cite{stemp2024tomography}.

The use of geometric gates \cite{filidou2012ultrafast,waldherr2014quantum} brought a breakthrough in the multi-qubit operation of atom-based spin qubits in silicon. A nuclear 2-qubit CZ-gate can be obtained by performing an electron-spin $2\pi$-rotation, conditioned on a particular multi-spin nuclear state. The only condition for this to succeed is having an electron spin resonance (ESR) frequency depending on the state of more than one nucleus. In silicon, this was first demonstrated using a pair of ion-implanted $^{31}$P donors, spaced by $\sim 6.5$~nm and hyperfine-coupled to the same electron \cite{madzikPrecisionTomographyThreequbit2022}. This was later extended to ion-implanted $^{31}$P donors spaced by $\sim 19$~nm, each with their own donor electron coupled by a fixed $J$ \cite{stempScalableEntanglementNuclear2025}. Nuclear geometric gates have been applied to clusters of donors fabricated with a scanning-tunnelling microscope (STM), enabling operations across up to 11 nuclear spin qubits \cite{edlbauer202511} and quantum error detection \cite{zhang2025demonstration}. These methods effectively shift the experimental challenge from that of locally gating electron-electron interactions (as in quantum dot systems), to that of engineering bespoke electron and nuclear spin resonance spectra.

An emerging direction in quantum computing is the use of systems with Hilbert space dimension $d>2$ (`qudits') \cite{wang2020qudits}. These are naturally embodied by atomic nuclei with spin $I>1/2$, where $d=2I+1$. They can host efficient quantum error correction codes \cite{grossDesigningCodesInteractions2021,omanakuttan2024fault,lim2025designing}, with code distance growing with $I$. Any group-V donor can be introduced in silicon nanoelectronic devices by ion implantation \cite{jakob2024scalable}. All donors other than $^{31}$P have $I>1/2$ \cite{morello2020donor}; the heavier isotope of antimony ($^{123}$Sb) has $I=7/2$, corresponding to a large $d=8$ (or $d=16$, when the donor electron is included \cite{fernandezdefuentesNavigating16dimensionalHilbert2024}), and a relatively small hyperfine coupling of $A\approx 100$~MHz, which facilitates quantum nondemolition (QND) measurement of the nuclear spin \cite{plaHighfidelityReadoutControl2013,joeckerErrorChannelsQuantum2024,vaartjes2025maximizing}. $^{123}$Sb has been used to encode and manipulate Schr\"{o}dinger cat states \cite{yu2025schrodinger,vaartjesCertifyingQuantumnessNuclear2025}, which constitute the basis for logical encodings that exploit the strong noise bias of the system \cite{gross2024hardware}.

Heavy group-V donors like $^{123}$Sb also offer another advantage, which we exploit in this work. The heavier mass greatly reduces the lateral and vertical straggle during ion implantation \cite{jakob2024scalable} compared to $^{31}$P. Crucially, the straggle is $\sim 5$~nm for implantation energies around 10~keV. This means that, if one could implant two Sb ions, each carrying 10~keV of energy, in the exact same target location, they would come to rest with a mean separation on the order of $\sim 5-10$~nm. This is ideal for sharing a hyperfine-coupled electron and enabling geometric gates between the nuclei.

Here, we present an experiment where such a scenario is deliberately created. For the device measured in this work (Fig.~\ref{fig:1}a) we implant Sb$_2^+$ molecule ions at 22~keV energy, corresponding to 11~keV per Sb (see Methods). Upon hitting the surface and entering the body of the device, the constituent atoms break apart and continue their trajectories semi-independently \cite{holmes2024improved,bouvier2025atomistic,adshed2026isotopically} until they come to rest. A simulations of the atoms' trajectories \cite{zieglerSRIMStoppingRange2010}, performed assuming the molecule breaks apart upon hitting the surface and the atoms travel independently from there onward, predicts an average depth of $4.9$~nm below the Si/SiO$_2$ interface, and a mean distance $\langle r \rangle_{\text{Sb-Sb}}=6.5$~nm between the atoms (Fig.~\ref{fig:1}b, inset). However, this value should be taken as an upper bound. Recent molecular dynamics simulations predict that the atoms do not break apart until they are a few nanometres inside the solid \cite{bouvier2025atomistic}. This would result in a lower value of $r_{\text{Sb-Sb}}$, since the atoms have less kinetic energy left for straggling when the molecule dissociates into two Sb fragments. We will show that our spatial localisation results are consistent with such prediction. Aside from the donor implantation strategy, the fabrication and operation of the device is similar to earlier experiments \cite{fernandezdefuentesNavigating16dimensionalHilbert2024,yu2025schrodinger} (see Methods).

\section{Hamiltonian of the antimony molecule}
\label{sec:ESRNMR}
\begin{figure*}
    \centering
    \includegraphics[scale=0.6]{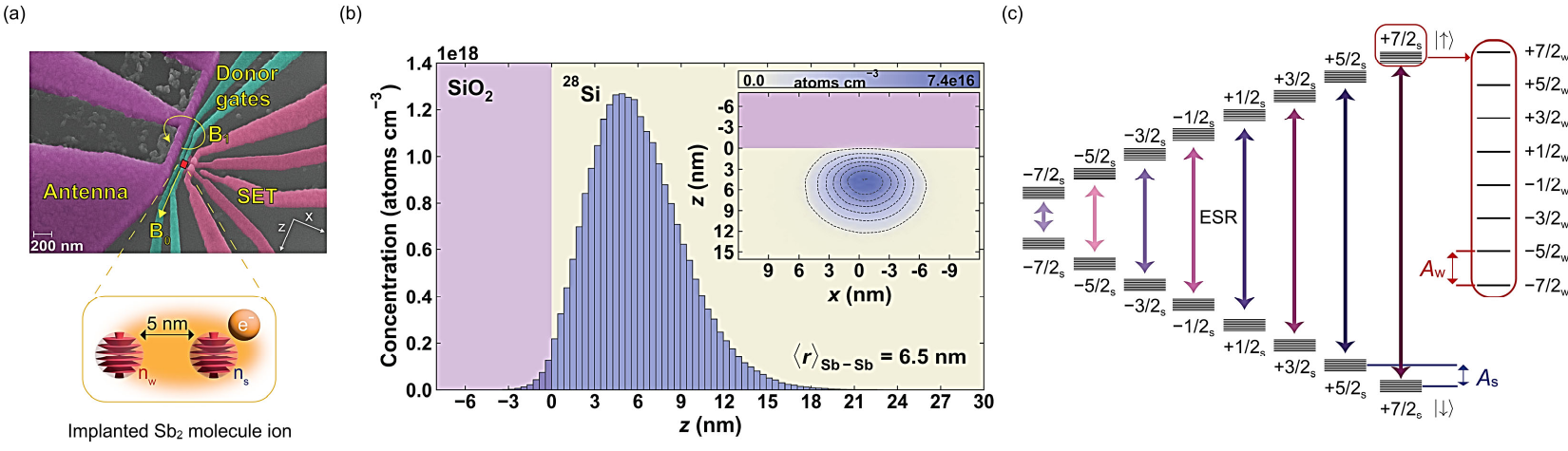}

    \caption{\textbf{\ce{Sb2}-1e system and nano-electronic device layout.} (\textbf{A}) False colour scanning electron microscope (SEM) image of the device measured in this work. The \ce{Sb2} molecule is implanted in the red region surrounded by electrostatic donor gates (teal) to control the electrochemical potential of the donors. The antenna (purple) is used to control the spin state of the electron and two nuclei while the single electron transistor (SET, shown in pink) is used to readout the electron spin state. The studied molecule is composed of two 7/2-spin $^{123}\ce{Sb}$ nuclei asymmetrically hyperfine coupled to a single electron. 
    (\textbf{B}) Simulated depth concentration profile of $^{123}\ce{Sb}$ donor atoms resulting from the implantation of 22 keV $^{123}\ce{Sb}_{2}^{+}$ molecule ions at a fluence of $\Phi=5\times10^{11}$ cm$^{-2}$ into $^{28}$Si and through a 7.5 nm SiO$_2$ surface layer. We assume a quasi-instantaneous molecule ion dissociation upon impact as approximation which results in two simultaneously occurring 11~keV $^{123}\ce{Sb}^{+}$ ion stopping events. The mean depth of $^{123}\ce{Sb}$ donors below the Si/SiO$_2$ interface is 4.9~nm, and $\langle r \rangle_{\text{Sb-Sb}}=6.5$~nm is the mean separation between two $^{123}\ce{Sb}$ donor atoms from the same molecule ion due to straggling. The inset illustrates a 2D cross sectional contour plot of the simulated lateral and depth straggling profiles. (\textbf{C}) Spin states and energy diagram of the Sb$_2^+$ system in $^{28}$Si. The Hilbert space dimension is $d=8\times8\times2 = 128$. The substantial hyperfine coupling $A_s$ between the electron and $n_s$ results in a strong dependence of the ESR frequency on the spin state of the strongly coupled nucleus ($\lvert m_I \rangle _s$). Every state is then further split into 8 states separated by $A_w$ due to the weak hyperfine coupling between the electron and $n_w$.} 
    \label{fig:1}
\end{figure*}

The Hamiltonian we wish to design comprises two $^{123}$Sb nuclear spins, both hyperfine-coupled to the same electron. Key to the operation of the system is the difference in hyperfine coupling that each nucleus has to the common electron. Throughout this work, we label the strongly and weakly bound nuclei $n_{\rm s}$ and $n_{\rm w}$, respectively, as shown in Fig. ~\ref{fig:1}a. The hyperfine coupling between each nuclei and the shared electron are denoted as $A_{\rm s}$ and $A_{\rm w}$, respectively. This condition ensures that the ESR frequency depends on the joint state of both nuclear spins. With one donor electron and two group-V donor nuclei, the system is positively charged (Sb$_2^+$) and the Hamiltonian (in units of frequency) takes the form:

\begin{equation}
    \begin{aligned}
            \hat{\mathcal{H}}_{\ce{Sb2^+}} =& -\gamma_n B_0 (\hat{I}_z^w + \hat{I}_z^s) + \gamma_e B_0 \hat{S}_z \\
            & + \hat{S} \cdot (A_w\hat{I}^w + A_s\hat{I}^s),
    \end{aligned}
\end{equation}

\noindent where $\gamma_e = \SI{27.960}{\giga\hertz\per\tesla}$ and $\gamma_n = \SI{5.514}{\mega\hertz\per\tesla}$  are, respectively, the gyromagnetic ratios of the electron and $^{123}$Sb nucleus \cite{frankeNuclearSpinsHeavy2018} and $B_0 = \SI{1.311}{\tesla}$ is an externally applied magnetic field. 
$\hat{I}_\alpha^s$, $\hat{I}_\alpha^w$ and $\hat{S}_{\alpha}$ are, respectively, the $I = 7/2$ spin operators of $n_{\rm s}$ and $n_{\rm w}$ and the $S = 1/2$ spin operator of the electron along the Cartesian axis $\alpha$.  
In addition, the Hamiltonian of two nuclear spins with $I>1/2$ contains a quadrupolar contribution for each nucleus (see Eq.~\ref{HQ} below
), which can be safely neglected when the electron spin is present. 

The Sb$_2^+$ system has Hilbert space dimension $d=128$ as shown in Fig. ~\ref{fig:1}c. Since $\gamma_n B_0 \gg A_{\rm w,s}$, 
we can approximate the eigenstates of $\hat{\mathcal{H}}_{\ce{Sb2^+}}$ as the tensor product between the eigenstates of $I_z^w$ ($\ket{m_I}_{\rm w}$), $I_z^s$ ($\ket{m_I}_{\rm s}$), with $m_I \in \{-I,\dots, I\}$, and $S_z$ ($\ket{\downarrow}, \ket{\uparrow}$). In the following, we denote $m_I$ as $m$ for convenience.
The eigenergies of the system are depicted in Fig.~\ref{fig:1}c. The main structure is composed of two manifolds of 8 clusters of levels, each manifold corresponding to the $\ket{\downarrow}$ or $\ket{\uparrow}$ electron spin orientation, and with a spacing $A_{\rm s}$ between the clusters, determined by the orientation of $n_{\rm s}$. Each cluster is further split into 8 levels, spaced by $A_{\rm w}$, depending on the orientation of $n_{\rm w}$.

The silicon nanoelectronic device structure adopted in this work allows us to control the charge state of the donor cluster. When the shared electron is removed to create the Sb$_2^{2+}$ system, the ionized spin Hamiltonian includes only nuclear spin terms:
\begin{equation}
    \begin{aligned}
        \hat{\mathcal{H}}_{\ce{Sb2^{2+}}}  = & -\gamma_n B_0 (\hat{I}_z^w + \hat{I}_z^s) + \hat{\mathcal{H}}_{\rm Q},
    \end{aligned}
\end{equation}
\noindent where $\hat{\mathcal{H}}_{\rm Q}$ is the nuclear electric quadrupole Hamiltonian:
\begin{equation}
    \begin{aligned}
            \hat{\mathcal{H}}_{\rm Q} =& \sum_{\mathclap{\alpha,\beta\in\{x,y,z\}} } Q_{\alpha\beta}^w \hat{I}_{\alpha}^w \hat{I}_{\beta}^w + \sum_{\mathclap{\alpha,\beta\in\{x,y,z\}}} Q_{\alpha\beta}^s \hat{I}_{\alpha}^s \hat{I}_{\beta}^s.
            \label{HQ}
    \end{aligned}
\end{equation}
In the silicon lattice, the wavefunctions of each nuclei are strongly confined in space, leading to a negligible overlap of the two nuclear wavefunctions when they are a few nanometres apart \cite{madzikPrecisionTomographyThreequbit2022}. In addition, the nuclear dipole-dipole interaction is expected to be only a few \si{\hertz} along the most favourable axis and can be neglected. The Sb$_2^{2+}$ Hamiltonian therefore contains only the Zeeman and quadrupolar terms and the two nuclear spins are considered to be completely independent.

The quadrupole couplings $Q_{\alpha\beta}^s$, $Q_{\alpha\beta}^w$ arise from the interaction between the non-spherical charge distribution of the nuclei \cite{frankeInteractionStrainNuclear2015,asaadCoherentElectricalControl2020} and the local electric field gradient (EFG) generated by the electrostatic gates and lattice strain. Typical values in silicon devices are $Q_{\alpha\beta} \approx 10$~kHz (see section~\ref{subsec:quadrupole_eqs}). We note that since the hyperfine coupling term has vanished due to the absence of the electron, the quadrupolar interaction experienced independently by the nuclei can no longer be neglected.

The ionized Sb$_2^{2+}$ system has Hilbert space dimension $d=64$. Since $\gamma_{\rm n}B_0 \approx 7.228~ \mathrm{MHz} \gg Q_{\alpha\beta}$, the eigenstates of the Sb$_2^{2+}$ Hamiltonian are approximately equal to the tensor products of $\ket{m}_{\rm s,w}$. However, the quadrupole term has the key role of creating unequal energy differences between adjacent pairs of eigenstates. This enables universal $SU(8)$ control of the $^{123}$Sb nuclear spin \cite{yu2025schrodinger}, and the creation of non-classical spin states \cite{vaartjesCertifyingQuantumnessNuclear2025}. For two nuclei in different locations within a non-uniform strain profile, one expects $Q_{\alpha\beta}^{\rm s} \neq Q_{\alpha\beta}^{\rm w}$. Therefore, the two nuclei can be spectroscopically resolved and addressed independently, even in the absence of a hyperfine-coupled electron. This is a crucial difference between the Sb$_2$ system and clusters of $^{31}$P donors. For the $I=1/2$ $^{31}$P, individual addressing of the nuclei can only be achieved in the presence of an asymmetrically hyperfine-coupled electron, which typically shortens the nuclear coherence times. Moreover, since nuclear readout always proceeds via spin-dependent electron tunnelling, the removal of the electron brings all $^{31}$P nuclei exactly in resonance with each other, unlocking dipolar flip-flops between them \cite{monir2024impact} which affect the QND nature of the measurement. With Sb$_2$, the different quadrupole terms ensure that the nuclear spins remain `frozen' even in the absence of a hyperfine-coupled electron \cite{mkadzik2020controllable}.

\section{Spin resonance spectroscopy}

We use ESR spectroscopy to demonstrate the presence of two \ce{Sb} atoms asymmetrically coupled to an electron, then extract the values of the hyperfine couplings between the electron and the nuclear spins. The NMR spectra of both nuclei are determined using the knowledge of the ESR frequencies to read out the nuclear spin states \cite{yu2025schrodinger}. 

\begin{figure*}
    \centering
    \includegraphics[scale=1]{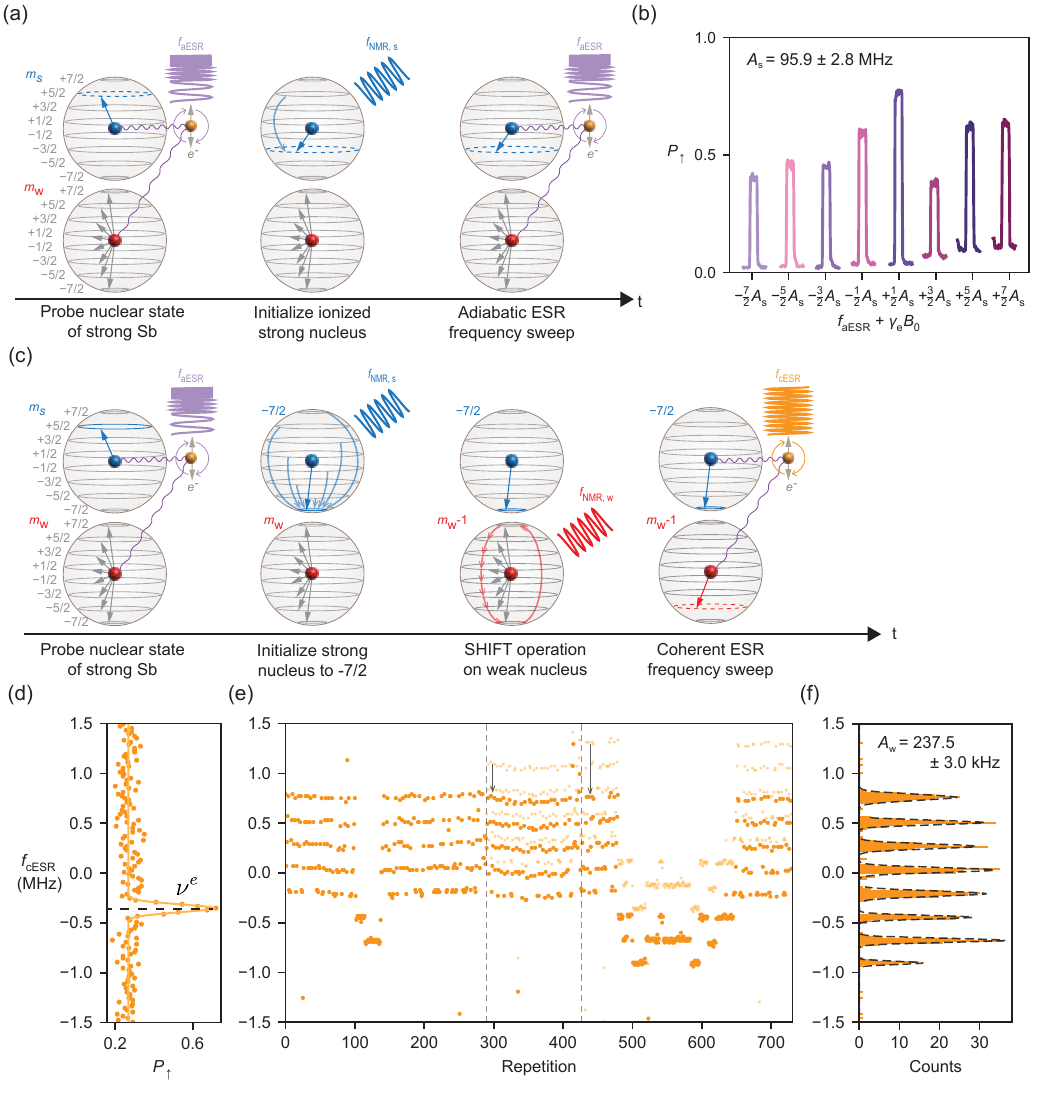}
    \caption{\textbf{ESR spectroscopy of the \ce{Sb2}-1e molecule.} (\textbf{A}) Pulse sequence performed to obtain the adiabatic ESR (aESR) spectrum shown in \textbf{B}. Here we give an example where $n_s$ is found in $\lvert +5/2 \rangle_s$ and is initialized to $\lvert -3/2 \rangle_s$ via NMR pulses for a subsequent aESR frequency scan. (\textbf{B}) Adiabatic ESR spectrum  exhibiting eight equally spaced peaks separated by $A_{\rm s} = 95.9 \pm 2.8\,\si{\mega\hertz}$ with the frequency axis centred at
    $\gamma_{\mathrm{e}} B_{\mathrm{0}} = 36.66\,\mathrm{GHz}$. The resonant peaks are colour coded with respect to the ESR transitions of Fig.~\ref{fig:1}c. (\textbf{C}) Pulse sequence performed to obtain the coherent ESR (cESR) spectrum shown in \textbf{D}. The molecule is ionised to allow the initialisation of $n_s$ into $\lvert -7/2 \rangle_s$. The spin state of $n_w$ is then shifted from $\lvert m \rangle_w$ to $\lvert m - 1 \rangle_w$ via the SHIFT operation. (\textbf{D}) Coherent ESR spectrum where the resonance frequency of the electron is noted $\nu^e$. (\textbf{E}) Tracking of $\nu^e$ over 730 repetitions of the pulse sequence shown in \textbf{C}. $\nu^e$ explores eight different values corresponding to the eight possible spin states of $n_w$. We also record two stochastic jumps of $\nu^e$ indicated by dashed lines. The grey arrows depict how the jumps were compensated. (\textbf{F}) Histogram of the ESR frequency $\nu^e$ when the two stochastic frequency jumps are compensated for. We fit Gaussian functions and extract $A_{\rm w} = 237.5 \pm 3.0\,\si{\kilo\hertz}$ from the mean spacing between the 8 possible values of $\nu^e$.}
    \label{fig:2}
\end{figure*}

Without a priori knowledge of the exact values of the Hamiltonian parameters and the state of the nuclear spins, the instantaneous ESR frequency can span a range of hundreds of megahertz. We thus employ electron spin inversion by adiabatic passage (aESR) \cite{lauchtHighfidelityAdiabaticInversion2014}, followed by electron spin readout via spin-dependent tunnelling \cite{morello2010single}. Once the first ESR frequency is found, we remove the electron from the donor system and search for NMR transitions  around the value $f^{\rm NMR} \approx \gamma_{\rm n}B_0 = 7.228$~MHz, until the ESR frequency jumps to a different value. We iterate the process (Fig.~\ref{fig:2}a) until we are able to consistently switch the nuclear state and thereby record the complete ESR spectrum (Fig.~\ref{fig:2}b). This result provides evidence of a hyperfine-coupled Sb nucleus, with $A_{\rm s} = 95.9 \pm 2.8$~MHz, slightly lower than the value $A = 101.51$~MHz for a Sb donor in bulk silicon \cite{feher1959electron}. The large uncertainty in $A_{\rm s}$ is due to the artificial broadening of the spectral lines introduced by the adiabatic frequency chirp.

Next, we look for evidence of a second, weakly-coupled nucleus by switching to coherent ESR $\pi$-pulses (cESR), which invert the electron spin only within the spectral width of the pulse.

We initialise the strongly coupled nucleus in the $\ket{-7/2}_s$ state and monitor the cESR frequency while cycling through the 8 possible spin states of $n_w$ by applying the SHIFT operation (see Methods). This operation shifts the nuclear state from $\ket{m}_w$ to $\ket{m-1}_w$ (Extended Data Fig.~\ref{fig:exd_SHIFT}), except for the lowest eigenstate $\ket{-7/2}_w$, which is shifted to $\ket{7/2}_w$.

We repeat the pulse sequence in Fig. ~\ref{fig:2}c while tracking the ESR frequency $\nu^e$. For each repetition, we fix the state of $n_s$, shift the state of $n_w$ and sweep $f_{\text{cESR}}$ to determine $\nu^e$. The resulting evolution of $\nu^e$ (Fig. ~\ref{fig:2}e) shows that the ESR frequency explores a discrete set of values. 
For most repetitions of the experiment, $\nu^e$ sequentially explores 5 possible values. This corresponds to the SHIFT operation switching the spin state of $n_w$ from $\ket{-1/2}_w$ to $\ket{7/2}_w$. The reason for the difficulty in reaching all 8 expected states is further detailed in Methods~\ref{subsection:SHIFT} and Extended Data Fig. ~\ref{fig:exd_NMR_weak_3rd}.
Nevertheless, the remaining spin states from $\ket{-7/2}_w$ to $\ket{-3/2}_w$ are still occasionally explored by the system, as seen e.g. after repetition $\sim 100$ and $\sim 475$. 
This is due to random spin flips caused by ionisation shock when the electron is diabatically loaded and unloaded from the molecule to perform spin readout \cite{joeckerErrorChannelsQuantum2024,vaartjes2025maximizing}.

Additionally, we observed stochastic jumps of the whole pattern of ESR frequencies, examples of which are highlighted by the vertical dashed lines in Fig. ~\ref{fig:2}e. 
These random jumps, here with typical amplitude $\approx 0.5 - 1$~MHz, may arise from nuclear spin flips of residual $^{29}$Si atoms, hyperfine-coupled to the electron \cite{pla2014coherent} or low frequency charge noise modulating the electron g-factor \cite{culcerDephasingSiSpin2009,chanAssessmentSiliconQuantum2018}.

We manually compensate for the spurious frequency jumps and bin the value of $\nu^e$ in the histogram shown in Fig. ~\ref{fig:2}f.
After the correction, we observe that the $\nu^e$ histograms exhibits 8 equally spaced peaks. This makes it natural to interpret these peaks as arising from the 8 possible spin states of $n_{\rm w}$, coupled to the common electron by a hyperfine coupling $A_{\rm w} = 237.5 \pm 3.0\,\si{\kilo\hertz}$.

\begin{figure*}
    \centering
    \includegraphics[scale=1]{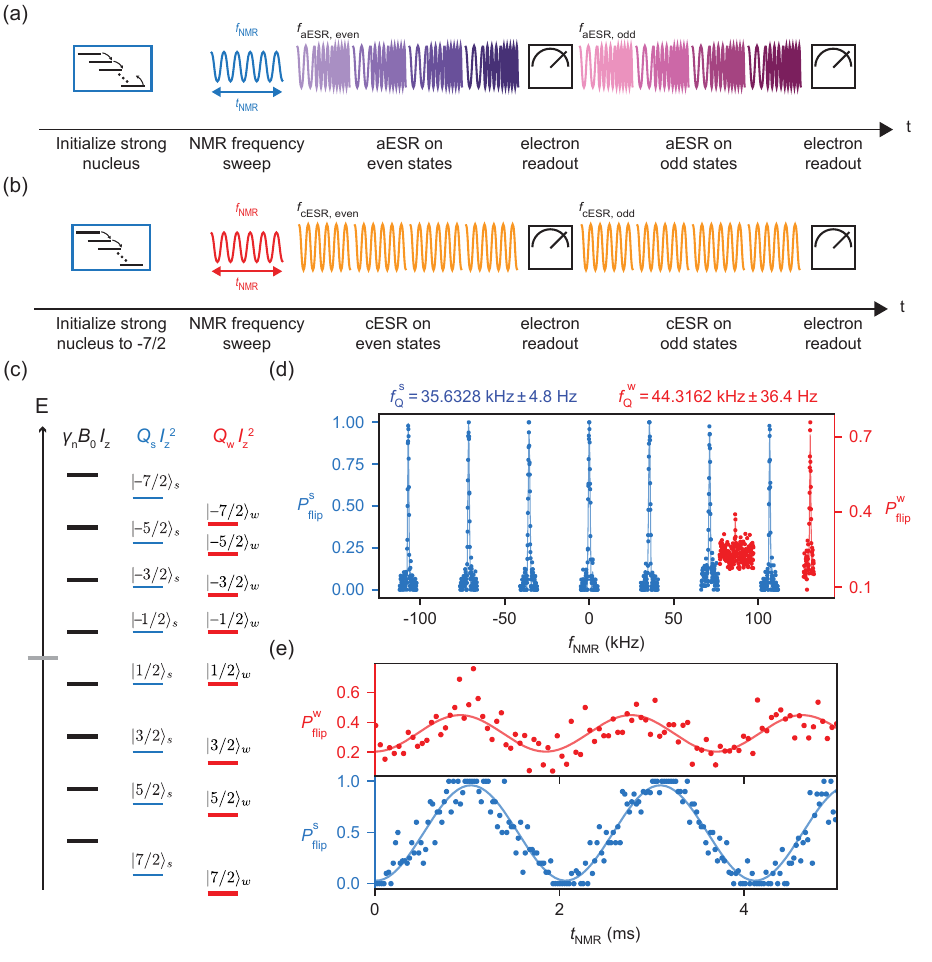}
    \caption{\textbf{NMR spectroscopy of the \ce{Sb2^2+} molecule.} (\textbf{A}) Pulse sequence used to obtain the NMR spectrum of $n_s$. While the molecule is ionized, $n_s$ is initialized in the $\ket{m}_s$ spin state followed by the application of a monochromatic NMR pulse at frequency $f_{\text{NMR}}$. The parity of the spin state of $n_s$ is read using adiabatic ESR pulses with colours corresponding to Fig.~\ref{fig:1}c. (\textbf{B}) Pulse sequence used to obtain the NMR spectrum of $n_w$. The parity of the spin state of $n_w$ is read via QND readout using cESR $\pi$-pulses. Here, the colours of the coherent ESR pulses corresponding to their frequencies are essentially the same, since $f_{\text{cESR}}$ only varies by $\pm 1$ MHz, as shown in Fig.~\ref{fig:2}f. (\textbf{C}) Energy diagram of the uncoupled pair of \ce{Sb} atoms. The Zeeman interaction creates an equal spacing of $\gamma_n B_0$ in between the spin projections. In addition, the two nuclei experience a quadrupolar interaction $Q_s I_z^2$ and  $Q_w I_z^2$ for $n_s$ and $n_w$, respectively, allowing individual addressing of the 7 NMR frequencies for each nucleus. (\textbf{D}) Combined NMR spectrum obtained after performing the pulse sequence presented in \textbf{A} for every possible initialisation of $\ket{m}_s$ (blue) and the pulse sequence in \textbf{B} for 2 resolvable resonances of $\ket{m}_w$ (red). In blue (red) we record the probability $P_{flip}^s$ ($P_{flip}^w$) for $n_s$ ($n_w$) to flip spin state parity. The spectrum of $n_s$ displays 7 clear NMR resonances separated by the quadrupolar interaction $f_Q^s = 35.6328 \ \si{\kilo\hertz} \pm 4.8 \ \si{\hertz}$. Two resonances separated by $f_Q^w = 44.3162 \ \si{\kilo\hertz} \pm 36.4 \ \si{\hertz}$ are observed for $n_w$. Here, the frequency axis has been centered at $\gamma_n B_0$. (\textbf{E}) Rabi oscillations between $\ket{5/2}_w \leftrightarrow \ket{7/2}_w$ (red) and $\ket{5/2}_s \leftrightarrow \ket{7/2}_s$ (blue).} 
    \label{fig:3}
\end{figure*}

Having completed the spectroscopy of the electron spin, we shift our focus to the doubly-charged \ce{Sb2^{2+}} system, with no hyperfine-coupled electron. The eigenenergies and associated eigenstates of $\hat{\mathcal{H}}_{\ce{Sb2^{2+}}}$ are depicted in Fig.~\ref{fig:3}c. The Zeeman interaction, shown in black, uniformly distributes the energies of the 8 possible states of both nuclei by $\gamma_n B_0 = \SI{7.228}{\mega\hertz}$. This interaction is linear is $I_z$ and has the same value for both nuclei ($B_0$ is extremely uniform over the length scales of interest here), and would not suffice for selective driving of neighbouring $\Delta m=\pm 1$ spin state transitions. 

Conversely, the quadrupole term is proportional to $I_z^2$ and can differ between the two donors even if spaced by just a few nanometres (see section~\ref{sec:localization}), allowing selective addressing of all NMR transitions. This results in two sets of 7 NMR frequencies, spaced to first-order by $f_Q^s$ and $f_Q^w$, which allow for the individual addressing of $n_s$ and $n_w$, respectively. The NMR frequencies, denoted  $f^{\text{NMR}, \delta}_{m-1\leftrightarrow m}$, with $\delta = \{w,s\}$, are centred around $\gamma_n B_0$ and are given by:
\begin{equation}
    f^{\text{NMR}, \delta}_{m-1\leftrightarrow m} = \gamma_n B_0 + \left(m - \frac{1}{2}\right) f_Q^\delta.
    \label{eq:f_NMR}
\end{equation}
As noted by setting $m=1/2$ in Eq.~\ref{eq:f_NMR}, the NMR frequencies for transitions between the $\ket{\pm1/2}$ nuclear states are unaffected by the quadrupole term, resulting in $f^{\text{NMR}, w}_{-1/2\leftrightarrow 1/2} = f^{\text{NMR}, s}_{-1/2\leftrightarrow 1/2}$.
The sign of $f_Q^\delta$ dictates the ordering of $f^{\text{NMR}, \delta}_{m-1\leftrightarrow m}$. If $f_Q^\delta$ is positive (negative), the lowest frequency transition corresponds to the $\ket{-7/2}_\delta \leftrightarrow \ket{-5/2}_\delta$ ($\ket{7/2}_\delta \leftrightarrow \ket{5/2}_\delta$).

We now resolve the NMR spectrum of each nucleus and extract the values of $f_Q^s$ and $f_Q^w$ using the pulse sequences shown in Fig. ~\ref{fig:3}a and ~\ref{fig:3}b, respectively.
In both sequences, a coherent NMR $\pi$-pulse at frequency $f_{\textrm{NMR}}$ is generated by the antenna while the molecule is ionized, followed by nuclear spin-selective

Here we use QND parity readout of the nuclei, by only exciting the ESR frequencies corresponding to nuclear states with a fixed parity \cite{asaadCoherentElectricalControl2020}, where e.g. $ \{ \ket{-7/2}, \ket{-3/2}, \ket{1/2}, \ket{5/2} \}$ are even-parity states. Detecting a change in the spin state parity, $P^s_{flip}$ or $P^w_{flip}$, is sufficient to perform spectroscopy of the $\Delta m=\pm 1$ NMR transitions.

The pulse sequence shown in Fig. ~\ref{fig:3}a is repeated for every possible initial spin state of $n_s$, and results are compiled in Fig~\ref{fig:3}d in blue. 
The spectrum shows seven equally spaced peaks spread around $\gamma_n B_0$, corresponding to the seven $\Delta m = \pm 1$ NMR transitions of $n_s$.
We confirmed the attribution of the lowest frequency peak to the $\ket{-7/2}_s \leftrightarrow \ket{-5/2}_s$ NMR transition, the second lowest to $\ket{-5/2}_s \leftrightarrow \ket{-3/2}_s$, etc. via state selective QND readout (see Methods).

We find the centre of each NMR transition by fitting the measured line shape to the Rabi formula, then average the spacings between adjacent transition frequencies to extract the value of the quadrupolar splitting as $f_Q^s = 35.6328 \ \si{\kilo\hertz} \pm 4.8 \ \si{\hertz}$. The second-order quadrupole splitting (see section~\ref{sec:localization}) $f_q,2nd$ takes the value $\SI{-32.4}{\hertz}$.

Unlike $n_s$, we were not able to initialise $n_w$ in a specific spin state before performing its NMR spectroscopy, due to the unstable value of $\nu^e$ shown previously.
However, relying on random changes of the spin state of $n_w$ in between repetitions of the pulse sequence, it was possible to detect two out of the seven expected NMR peaks (Fig.~\ref{fig:3}d, red). The weakly coupled donor did not dwell in the other spin states for long enough to collect the full NMR spectrum.

To attribute the two NMR resonances to specific spin state transitions of $n_w$ we start by assuming that they are consecutive, corresponding to transitions $\ket{m-1}_w \leftrightarrow \ket{m}_w$ and $\ket{m}_w \leftrightarrow \ket{m+1}_w$ with $m \in \{-5/2,\dots, 5/2 \}$.
This allows us to extract, for now, only the absolute value of the quadrupole splitting $\lvert f_Q^w \rvert = 44.3162 \ \si{\kilo\hertz} \pm 36.4 \ \si{\hertz}$ by measuring the separation between the NMR frequencies.
Thanks to the extracted value of $\lvert f_Q^w \rvert$ and knowing that  $f^{\text{NMR}, w}_{-1/2\leftrightarrow 1/2}$ has to be found at exactly $f_{\text{NMR}} = \gamma_n B_0$ we can infer that the two resonances measured correspond to either $f^{\text{NMR}, w}_{-7/2\leftrightarrow -5/2}$ and $f^{\text{NMR}, w}_{-5/2\leftrightarrow -3/2}$ or $f^{\text{NMR}, w}_{7/2\leftrightarrow 5/2}$ and $f^{\text{NMR}, w}_{5/2\leftrightarrow 3/2}$  depending on the sign of $f_Q^w$.
Indeed, the rightmost peak is found at $f_{\text{NMR}} - \gamma_n B_0  =  \SI{130.7}{\kilo\hertz}$, close to the theoretical highest frequency that can be measured for $\Delta m =\pm1$ NMR transitions, being $f_{\text{NMR}} -\gamma_n B_0 = 3\lvert f_Q^w \rvert = \SI{132.9}{\kilo\hertz}$.
The sign of $f_Q^w$ is inferred using the coherent ESR spectrum shown in Fig. ~\ref{fig:2}e, where we showed that the SHIFT operation was efficient only on the highest spin projections of $n_w$.
Since the SHIFT operation relies on the careful calibration of the NMR frequencies, we can conclude that the measured peaks correspond to $\ket{7/2}_w \leftrightarrow \ket{5/2}_w$ and $\ket{5/2}_w \leftrightarrow \ket{3/2}_w$, meaning that $f_Q^w = +44.3162 \ \si{\kilo\hertz} \pm 36.4 \ \si{\hertz}$

To further confirm the correct attribution of the highest frequency resonance to $f^{\text{NMR}, w}_{7/2\leftrightarrow 5/2}$, we compare the Rabi rates of $n_s$ ($f^{\text{Rabi},s}_{m\leftrightarrow m-1}$) and $n_w$ ($f^{\text{Rabi},w}_{m\leftrightarrow m-1}$).
The rate is entirely defined by the nuclear spin projection of the states involved in the transition and the amplitude of the oscillating magnetic field generated by the antenna, $B_1$, along the sample $y$-axis \cite{fernandezdefuentesNavigating16dimensionalHilbert2024}:

\begin{equation}
    f^{\text{Rabi},\delta}_{m\leftrightarrow m-1} = \frac{1}{2} \sqrt{I(I+1)-m(m-1)} \gamma_n B_1.
    \label{eq:Rabi-rates}
\end{equation}

The two atoms, being only a few nanometers apart, are expected to experience the same $B_1$ value.
Therefore, the Rabi rate for the same transition should have the same value for the two nuclei.
To confirm this, we start by measuring the Rabi rate of the well known transition $\ket{7/2}_s \leftrightarrow \ket{5/2}_s$ of $n_s$ by sweeping the NMR coherent pulse length $t_{\text{NMR}}$ and fixing $f_{\text{NMR}} = f^{\text{NMR}, s}_{7/2\leftrightarrow 5/2}$. 
Similarly, we perform Rabi oscillations for the highest frequency resonance of $n_w$ and compare the fitted rate of $\SI{540.54}{\hertz}$ to the one found for $n_s$ (see Fig. ~\ref{fig:3}e). 
We find that despite a small discrepancy, the closest rate is the one that involves the highest and lowest spin projections of $n_s$, confirming that the highest frequency resonance found for $n_w$ is the one that corresponds to the $\ket{7/2}_w \leftrightarrow \ket{5/2}_w$ transition.

\section{Quadrupole-based localisation of the $^{123}$Sb atoms}
\label{sec:localization}

\begin{figure*}
    \centering
    \includegraphics[scale=1]{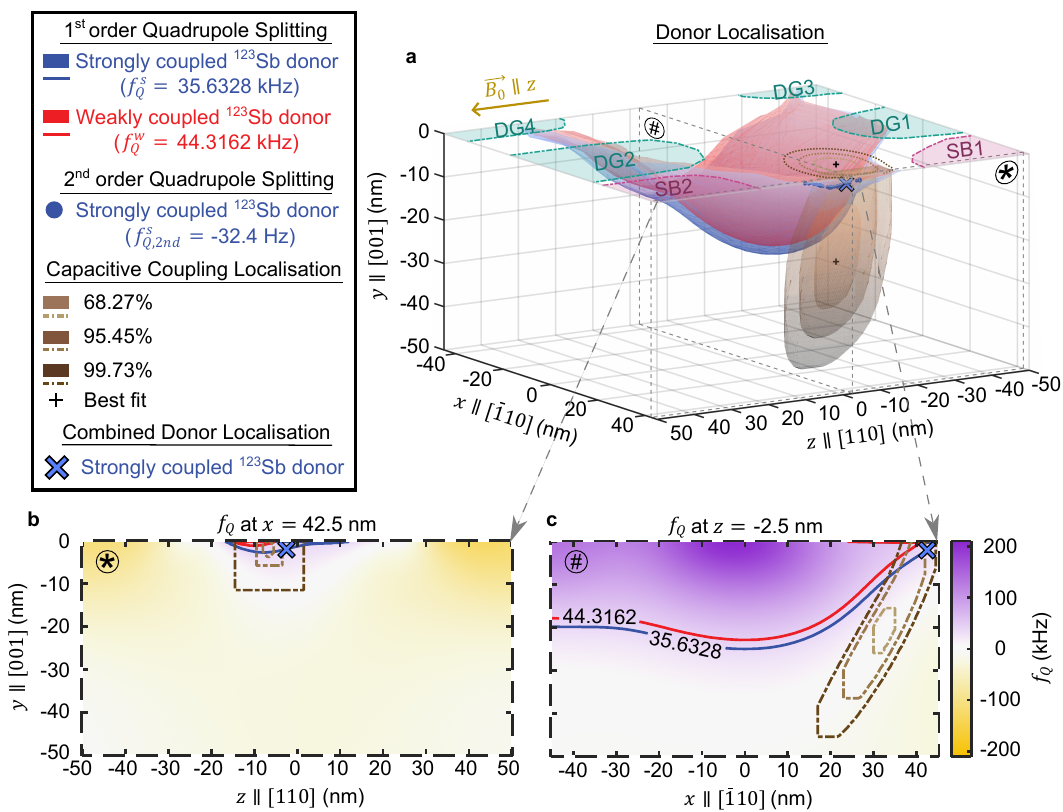}
    \caption{\textbf{Sb-Sb donor system localisation.}  \textbf{a,} Based on a combination of Solid Mechanics, Semiconductor and Electrostatics COMSOL simulations, the possible locations of the measured coupled $^{123}$Sb donors in the $\SI{100}{\nano\meter} \times \SI{90}{\nano\meter} \times \SI{50}{\nano\meter}$ silicon implantation window are plotted based on two sets of measured donor properties: the quadrupole splitting (strain and electric field dependent) of the strongly coupled (blue) and weakly coupled (red) donors and the capacitive coupling between the Sb-Sb system and the donor gates (DGs) and plunger gate (SPL) (orange-brown contours). Given the electron is more strongly coupled to one $^{123}$Sb donor in the \ce{Sb2} molecule, the position of this strongly coupled donor can be pinpointed using the overlap between the quadrupole splitting and capacitive coupling contours (the position $(z,x,y) = (-2.5, 42.5, -2)$~nm marked with the blue "X").  \textbf{b,c,} Two cuts taken at $x = \SI{42.5}{\nano\meter}$ (\textbf{b}) and $z = \SI{-2.5}{\nano\meter}$ (\textbf{c}) show the first-order quadrupole splitting, $f_Q$, distribution in the implantation window near the most likely strongly coupled donor position. At the most likely strongly coupled donor position $(z,x,y) = (-2.5, 42.5, -2)$~nm, the minimum distance between the strongly and weakly coupled donors is $\SI{2.3}{\nano\meter}$.}
    \label{fig:4}
\end{figure*}

In multi-donor quantum devices, the precise location of the donors has a drastic impact on the resulting spin Hamiltonian, and thus on the kind of quantum logic operations that the system can perform. Early work on $^{31}$P used a combination of capacitance, tunnel rates and hyperfine coupling to estimate the location of a single implanted donor \cite{mohiyaddin2013noninvasive}. Multi-donor clusters fabricated by STM lithography enable additional donor location methods based on spin spectroscopy, hyperfine couplings, atomistic tight-binding modelling, and Stark shift measurements \cite{wang2016characterizing,jones2023atomic}. Here we introduce a new spatial location tool, unique to quadrupolar nuclei, based upon the dependence of the quadrupole splitting on the local lattice strain and electric field \cite{asaadCoherentElectricalControl2020}.

After completing the spin resonance measurements, we warmed up and SEM-imaged the exact device used in the experiment (Fig. ~\ref{fig:1}a), so that the true gate structure could be modelled. We used the COMSOL Multiphysics software \cite{COMSOL} to simulate a rather large ($\SI{70}{\micro\meter} \times \SI{40}{\micro\meter}\times \SI{30}{\micro\meter}$) region of the device (Extended Data Fig. \ref{fig:exd4_gate_layout_volt_material}a), in order to model the thermal strain and electric field components within the $\SI{100}{\nano\meter} \times \SI{90}{\nano\meter} \times \SI{50}{\nano\meter}$ region where molecule ions were implanted. We found that the inclusion of large gate features in the model was crucial to obtain reliable values in the smaller area of interest.

Three COMSOL simulations (see Methods) were performed to model the physical properties of the measured device: (i) A solid mechanics simulation that modelled the thermal strain as the device cooled from $\SI{400}{\celsius}$ to the device operating temperature $\sim\SI{0.2}{\kelvin}$. $\SI{400}{\celsius}$ is the temperature at which we perform the final forming gas anneal, designed to passivate charge traps at the Si/SiO$_2$ interface, but also effective in strain-relaxing the aluminium gates.
(ii) A semiconductor simulation that estimated the negative Si/SiO$_2$ interface charge density present in the device, based on the measured SET turn-on characteristics (Extended Data Fig. \ref{fig:exd5_SET_turnon_measured+simulation}).
(iii) An electrostatics simulation that modelled the electric potential and electric field distribution, incorporating the estimated Si/SiO$_2$ interface charge density.

Using the $S$-tensor to relate lattice strain to EFG, and the $R$-tensor to relate electric field to EFG (see Methods), the COMSOL models allow us to calculate the locations within the device where one can expect the quadrupole splitting $f_Q$ to take the values observed in the experiments for the two donors. Such locations are plotted as `shells' in Fig. \ref{fig:4} for the strongly coupled (blue) and weakly coupled (red) donors, where the simulated first-order quadrupole splitting values matched the measured $f_Q^s$ and $f_Q^w$, respectively, within a confidence interval defined by 5 times their linewidths (to ensure continuous plotted shells).  Specific regions of the $f_Q^s$ shell are highlighted where the simulated second-order quadrupole splitting  matches the experimentally measured $f_{Q,2nd}^s = \SI{-32.4}{\hertz}$ value within a confidence interval defined by its $\SI{4.8}{\hertz}$ linewidth.  The localisation of the Sb-Sb system based on its capacitive coupling to the donor gates (DGs) and plunger gate (SPL) is also plotted as a set of contours (orange-brown) in the implantation region.  The overlap of the capacitive coupling localisation with the first-order and second-order quadrupole splitting values for the strongly coupled $^{123}$Sb donor pinpoints its most likely position in the implantation window as $(z,x,y) = (-2.5, 42.5, -2)$~nm (see Methods).  The minimum distance between the located $(-2.5, 42.5, -2)$~nm strongly coupled donor and the weakly coupled donor's quadrupole splitting shell is roughly $\SI{2.3}{\nano\meter}$.  The shallow $y=\SI{-2}{\nano\meter}$ strongly coupled donor and minimum $\SI{2.3}{\nano\meter}$ separation from the weakly coupled donor correspond with the simulated Sb$_2$ implantation profile and Sb-Sb pair-pitch distribution shown in Fig. \ref{fig:1}b.

\section{Outlook}

The nanofabrication, quantum measurement and device modelling tools presented in this work lay the foundations for multiple new directions in quantum coherent nanoscience \cite{heinrich2021quantum}.

Sb$_2$ molecules in silicon constitute the first model system that can accommodate universal quantum logic operations across multiple high-spin nuclei in the solid state. Efforts are underway to encode a logical qubit within a high-spin nucleus \cite{grossDesigningCodesInteractions2021}, using resource-efficient and noise-tailored encodings such as the cat code \cite{gross2024hardware,yu2025schrodinger}. Coupling two Sb nuclei to a common electron, and extending to multi-level atoms the geometric gates demonstrated earlier with $^{31}$P donors \cite{madzikPrecisionTomographyThreequbit2022,stempScalableEntanglementNuclear2025,edlbauer202511}, will provide the 2-qubit logic gate that completes the universal gate set. 

We have shown here that a spatially-varying lattice strain provides spectral addressability of the individual nuclear spins even in the absence of a hyperfine-coupled electron, unlike in the case of spin-1/2 nuclei. We can thus envisage future device structures where individual nuclear qudits are operated by default in the $A=0$ regime, and electrons are brought into contact only for short times and low values of $A$, to enact entangling operations \cite{witzel2026noise}.

Combining NMR spectroscopy on quadrupolar nuclei with advanced device modelling provides a unique toolbox to sense lattice strain at the near-atomic level. Strain engineering was a key factor in following Moore's law with classical transistors \cite{thompson2006uniaxial}. In semiconductor quantum devices, it profoundly affects spin-orbit coupling, valley splitting, and can be responsible for the formation of accidental quantum dots. Future work may seek to apply our spin and spatial spectroscopy methods to $I=9/2$ $^{73}$Ge nuclear spins. Such nuclei can be implanted in MOS quantum dot devices \cite{steinacker2026coupling} and are naturally present in Si/SiGe \cite{kerckhoff2021magnetic} and Ge/SiGe \cite{stehouwer2025exploiting} devices. Our quadrupole-based localisation methods could provide accurate strain information at the nanometre scale, under the same temperature and bias operations under which such devices operate.

\section*{Acknowledgments}

We thank B. Joecker for early versions of the simulation code. The research was funded by an Australian Research Council Discovery Project (project no. DP210103769), by the US Army Research Office (Contract no. W911NF-23-1-0113), and by the Australian Department of Industry, Innovation and Science (grant no. AUSMURI000002). A.M. acknowledges support from an Australian Research Council Laureate Fellowship (project no. FL240100181).
We acknowledge the facilities, and the scientific and technical assistance provided by the UNSW node of the Australian National Fabrication Facility (ANFF), and the Heavy Ion Accelerators (HIA) nodes at the University of Melbourne and the Australian National University. ANFF and HIA are supported by the Australian Government through the National Collaborative Research Infrastructure Strategy (NCRIS) program. Ion beam facilities employed by D.N.J. and A.M.J. were co-funded by the Australian Research Council Centre of Excellence for Quantum Computation and Communication Technology (Grant No. CE170100012).
S.H, L.A.O'N., A.V., B.W., M.R.v.B. and X.Y acknowledge support from the Sydney Quantum Academy. L.A.O'N. acknowledges support from the Commonwealth through an Australian Government Research Training Program Scholarship [DOI: https://doi.org/10.82133/C42F-K220]. 
The views and conclusions contained in this document are those of the authors and should not be interpreted as representing the official policies, either expressed or implied, of the Army Research Office or the United States Government. The United States Government retains, and by accepting the article for publication, the publisher acknowledges that the United States Government retains, a nonexclusive, paid-up,
irrevocable, worldwide license to publish or reproduce the published form of this work, or allow others to do so, for United States Government purposes.

\section*{Author contributions}   

S.H. and M.N. performed the spin resonance measurements and data analysis. 
L.A.O'N. developed and performed the donor localisation simulations.
D.H. and F.E.H. fabricated the device with A.S.D.'s supervision, on materials supplied by K.M.I..
R.S. wrote the data acquisition software.
D. H., M.R.v.B, X.Y., B.W., A.V., A.K. provided experimental input and assisted with device characterisation.
D.H., A.M.J. and D.N.J. designed and performed the ion implantation.
S.H., L.A.O'N.  M.N., D.H. and A.M. wrote the manuscript with input from all the authors. 
A.M. supervised the project.

\bibliographystyle{naturemag}
\bibliography{Sb2-paper}

\newpage
\section{Methods}

\subsection{Nuclear spin Hamiltonian and quadrupole splittings}
\label{subsec:quadrupole_eqs}

For an ionised donor with nuclear spin $I\geq1$, the spin Hamiltonian in frequency units is the sum of the Zeeman and quadrupole terms~\cite{asaadCoherentElectricalControl2020},
\begin{equation}
	\hat{H}=\hat{H}_Z+\hat{H}_Q.
	\label{eq:Hamiltonian}
\end{equation}
The static field $\vec{B}_0$, applied along $z$, couples to the nuclear spin $\vec{\hat{I}}=(\hat{I}_x,\hat{I}_y,\hat{I}_z)$ through
\begin{equation}
	\hat{H}_Z=-\gamma_n\vec{B}_0\cdot\vec{\hat{I}},
	\label{eq:Zeeman_term}
\end{equation}
where $\gamma_n=\SI{5.514}{\mega\hertz\per\tesla}$ is the gyromagnetic ratio of $^{123}$Sb in Si~\cite{frankeNuclearSpinsHeavy2018}. The quadrupole moment $q_n$ couples to the electric field gradient (EFG) at the nucleus through
\begin{equation}
	\hat{H}_Q=\frac{e q_n}{2I(2I-1)h}
	\sum_{a,b\in\{x,y,z\}}\mathcal{V}_{ab}\hat{I}_a\hat{I}_b,
	\label{eq:Quadrupole_term}
\end{equation}
where $\mathcal{V}_{ab}=\mathcal{V}_{ba}=\partial^2 V/(\partial a\,\partial b)$ for electric potential $V(x,y,z)$, $e$ is the elementary charge and $h$ is Planck's constant. For $^{123}$Sb, $I=7/2$~\cite{Audi2003} and $q_n=-0.69$ barn ($-0.69\times10^{-28}$~m$^2$)~\cite{Haiduke2006,Pyykko2008}.

Strain $\vec{\epsilon}$ and electric field $\vec{E}$ induce an EFG through the gradient-elastic tensor $S$ and electric field response tensor $R$, respectively. For a substitutional $^{123}$Sb donor in Si (site symmetry $T_{\mathrm d}$), we use device axes $x\parallel[\bar{1}10]$, $y\parallel[001]$ and $z\parallel[110]$~\cite{ONeill2021,Helbig1994,asaadPhD2019}. With the strain and EFG components ordered as $(xx,yy,zz,yz,xz,xy)$, the strain contribution is
\begin{equation}
	\vec{\mathcal{V}}^{\,\epsilon}=
	\begin{pmatrix}
		S_+ & -\tfrac{S_{11}}{2} & S_- & 0 & 0 & 0\\
		-\tfrac{S_{11}}{2} & S_{11} & -\tfrac{S_{11}}{2} & 0 & 0 & 0\\
		S_- & -\tfrac{S_{11}}{2} & S_+ & 0 & 0 & 0\\
		0 & 0 & 0 & 2S_{44} & 0 & 0\\
		0 & 0 & 0 & 0 & \tfrac{3S_{11}}{2} & 0\\
		0 & 0 & 0 & 0 & 0 & 2S_{44}
	\end{pmatrix}\vec{\epsilon},
	\label{eq:S_matrix}
\end{equation}
where $S_{\pm}=S_{11}/4\pm S_{44}$ with $S_{11}=2.0\times10^{22}$~V/m$^2$ and $S_{44}=5.9\times10^{22}$~V/m$^2$ for $^{123}$Sb in Si~\cite{ONeill2021}. The electric field contribution is
\begin{equation}
	\vec{\mathcal{V}}^{\,E}=
	\begin{pmatrix}
		0 & -R_{14} & 0\\
		0 & 0 & 0\\
		0 & R_{14} & 0\\
		0 & 0 & R_{14}\\
		0 & 0 & 0\\
		-R_{14} & 0 & 0
	\end{pmatrix}
	\begin{pmatrix}E_x\\E_y\\E_z\end{pmatrix},
	\label{eq:R_matrix}
\end{equation}
with $R_{14}\simeq1.7\times10^{12}$~m$^{-1}$ for $^{123}$Sb in Si \cite{asaadCoherentElectricalControl2020}. To first order, these contributions add to produce
\begin{equation}
	\vec{\mathcal{V}}=S\vec{\epsilon}+R\vec{E}.
	\label{eq:EFG_sum}
\end{equation}

Substituting the local EFG into Eqs.~(\ref{eq:Quadrupole_term}) and~(\ref{eq:Hamiltonian}) gives the Hamiltonian at each donor position. Labelling its eigenstates by $m_I$, we obtain the transition frequencies
\begin{equation}
	f_{m_I-1\leftrightarrow m_I}=
	\langle m_I-1|\hat{H}|m_I-1\rangle-\langle m_I|\hat{H}|m_I\rangle.
	\label{equation:f_transition}
\end{equation}
The mean first- and second-order quadrupole splittings follow from successive differences of the transition frequencies $f_m\equiv f_{m-1\leftrightarrow m}$,
\begin{align}
	f_Q &= \frac{1}{2I-1}\sum_{m=-(I-1)}^{I-1}(f_{m+1}-f_m),
	\label{equation:f_Q}\\
	f_{Q,2nd} &= \frac{1}{2I-2}\sum_{m=-(I-1)}^{I-2}
	(f_{m+2}-2f_{m+1}+f_m).
	\label{equation:f_Q_2nd}
\end{align}
We used the dependence of these splittings on local strain and electric field to estimate the positions of the implanted donors.

\subsection{Device fabrication}
\label{subsec:fab}

We fabricated the device on a 900-nm epitaxial layer of $^{28}$Si (730~ppm residual $^{29}$Si) grown on a natural Si handle wafer. Thermal diffusion of phosphorus and boron formed the n-type ohmic leads and p-type channel stoppers, respectively. We grew a 7.5-nm gate oxide by ultra-dry oxidation and a surrounding 200-nm field oxide by wet oxidation. To introduce the two donors, we implanted $^{123}$Sb$_2^+$ molecule ions at normal incidence through a $90\times100$~nm opening patterned by electron-beam lithography in a poly(methyl methacrylate) resist. The implantation energy was 22~keV per molecule and the fluence was $5\times10^{11}$~cm$^{-2}$. A two-step rapid thermal anneal in nitrogen (\SI{620}{\celsius} for \SI{5}{\minute}, then \SI{1000}{\celsius} for \SI{10}{\second}) repaired implantation damage and activated the donors. We patterned three aluminium gate layers by electron-beam lithography and deposition, with native Al$_2$O$_3$ insulating adjacent layers. A final \SI{15}{\minute} anneal at \SI{400}{\celsius} in forming gas (95\% N$_2$, 5\% H$_2$) passivated interface traps.

\subsection{Experimental setup}

We wire-bonded the device to a gold-plated printed circuit board, mounted it in a copper enclosure inside a superconducting solenoid and cooled it to \SI{18}{\milli\kelvin} in a Bluefors BF-LD400 dilution refrigerator. The solenoid supplied a static field of \SI{1.311}{\tesla}. A QDAC-II supplied the d.c. gate voltages. For fast donor-gate pulses, a room-temperature resistive combiner added the a.c. output of a Quantum Machines OPX-1000 to the d.c. bias. We used graphite-coated coaxial cables and low-pass filters at the mixing-chamber plate, with cut-offs of \SI{80}{\mega\hertz} for the a.c. donor-gate signals and \SI{20}{\hertz} for the d.c. gate signals.

A Rohde \& Schwarz SGS100A/SGU100A microwave source with single-sideband modulation drove electron spin resonance (ESR) near \SI{36}{\giga\hertz}. The OPX-1000 generated the nuclear magnetic resonance (NMR) pulses near \SI{7}{\mega\hertz}. A Marki Microwave DPX-1721 diplexer combined the ESR and NMR signals before they entered the refrigerator. A Femto DLPCA-200 amplified the single-electron transistor (SET) current, an SR560 filtered it and the OPX-1000 digitised it.

\subsection{SHIFT operation}
\label{subsection:SHIFT}
Drift in the electron resonance frequency $\nu_e$ made the state of the weakly coupled nucleus ($n_w$) difficult to track. The ideal SHIFT operation steps $n_w$ irrespective of its initial state and leaves the strongly coupled nucleus ($n_s$) unaffected. In the $I_z^w$ basis, its action is
\begin{equation}
	\mathrm{SHIFT}\ket{m}_w =
	\begin{cases}
		\ket{m-1}_w, & m>-7/2,\\
		\ket{7/2}_w, & m=-7/2.
	\end{cases}
\end{equation}
The sequence addresses the seven NMR transitions of $n_w$ with successive $\pi$ pulses (Extended Data Fig.~\ref{fig:exd_SHIFT}b). Each resonant pulse exchanges the populations of two adjacent levels (Extended Data Fig.~\ref{fig:exd_SHIFT}c).

\subsection{Nuclear spin readout}

\subsubsection{ESR calibration}
\label{subsection:ESR_details}
We identified the eight ESR frequencies associated with $n_s$ by initialising the nucleus in each nuclear state and pulsing adiabatically over \SI{20}{\mega\hertz} for each step of the frequency sweep (Fig.~\ref{fig:2}b). These adiabatic ESR (aESR) frequencies enabled quantum non-demolition (QND) readout of $n_s$ during NMR spectroscopy.


With $n_s$ in $\ket{-7/2}_s$, we repeated monotonic coherent ESR (cESR) sweeps around the lowest aESR resonance where we find the peak frequency varied between repetitive sweeps. We recorded its frequencies over an extended series of sweeps and used them for QND readout during NMR spectroscopy of $n_w$.

\subsubsection{Weak-donor NMR calibration}
SHIFT requires seven transition frequencies and their corresponding $\pi$-pulse durations. We resolved only two transitions of $n_w$, $\ket{7/2}_w \leftrightarrow \ket{5/2}_w$ and $\ket{5/2}_w \leftrightarrow \ket{3/2}_w$ with confidence. A suspected $\ket{3/2}_w \leftrightarrow \ket{1/2}_w$ was rejected as the fitted Gaussian peak amplitude was comparable to the background noise (Extended Data Fig.~\ref{fig:exd_NMR_weak_3rd}).

We inferred the five remaining undetermined frequencies assuming equal spacing $f_Q^w$ and a common central transition frequency ($\ket{-1/2}\leftrightarrow\ket{1/2}$) for both nuclei, as the first-order quadrupole shift vanishes for this transition. We used the corresponding $\pi$-pulse durations measured for $n_s$, assuming comparable durations for the two nuclei.

The green sequence in Extended Data Fig.~\ref{fig:exd_SHIFT}c illustrates incomplete transfer. Starting from $\ket{7/2}_w$, four resonant pulses take the nucleus to $\ket{-1/2}_w$. The final three pulses are off resonance, leaving it in that state.

To distinguish the eight electron resonances associated with $n_w$, we acquired 2,000 cESR sweeps, each preceded by SHIFT (Extended Data Fig.~\ref{fig:exd_cESR_Rabi}a). Extended Data Fig.~\ref{fig:exd_cESR_Rabi}b tracks $\nu_e$ over 730 of these sweeps that took around \SI{79}{\minute}.


\subsubsection{QND parity readout}
\label{subsection:QND_readout}
To measure the parity of $n_w$, we loaded an electron onto the molecule and applied a sequence of cESR $\pi$ pulses at the frequencies associated with odd nuclear states. We calibrated the pulse durations using electron Rabi oscillations (Extended Data Fig.~\ref{fig:exd_cESR_Rabi}d). After reading out the electron spin, we reinitialised it in its ground state and repeated the sequence at the frequencies associated with even states. We repeated the pair of sequences 50 times to estimate the electron spin-up probabilities $P_{\uparrow}^{\mathrm{odd}}$ and $P_{\uparrow}^{\mathrm{even}}$ and assigned parity using Table~\ref{tab:QND_truth}. For $n_s$, we used the same procedure with aESR pulses at the frequencies in Fig.~\ref{fig:2}b.

\begin{table}[h!]
	\centering
	\begin{tabular}{ccc}
		$P_{\uparrow}^{\mathrm{odd}}$ & $P_{\uparrow}^{\mathrm{even}}$ & Assignment \\ \hline
		$>\mathrm{th}$ & $<\mathrm{th}$ & Odd \\
		$<\mathrm{th}$ & $>\mathrm{th}$ & Even \\
		$>\mathrm{th}$ & $>\mathrm{th}$ & Discard \\
		$<\mathrm{th}$ & $<\mathrm{th}$ & Discard \\
	\end{tabular}
	\caption{\textbf{Nuclear parity assignment from electron spin-up probabilities.} We selected the threshold $\mathrm{th}$ for each measurement to maximise visibility. Typical values ranged from 0.3 to 0.7.}
	\label{tab:QND_truth}
\end{table}

\subsection{COMSOL simulations}

The three COMSOL models shared a $\SI{70}{\micro\meter}\times\SI{40}{\micro\meter}\times\SI{30}{\micro\meter}$ device geometry. We reconstructed the central $\SI{1}{\micro\meter}\times\SI{1}{\micro\meter}$ gate layout from a scanning electron micrograph of the device (Extended Data Fig.~\ref{fig:exd4_gate_layout_volt_material}a). Within the $\SI{100}{\nano\meter}\times\SI{90}{\nano\meter}\times\SI{50}{\nano\meter}$ implantation volume, we sampled six strain components, three electric field components and the electric potential at intervals of \SI{0.5}{\nano\meter} along $z$ and $x$ and \SI{0.25}{\nano\meter} in depth ($y$).

\subsubsection{Thermal strain}

We used the Solid Mechanics module to calculate the thermal strain during cooling to \SI{0.2}{\kelvin} \cite{asaadCoherentElectricalControl2020}. We assumed a strain-free device at the \SI{400}{\celsius} forming-gas anneal, which served to relax the aluminium gates and passivate Si/SiO$_2$ interface traps. Extended Data Fig.~\ref{fig:exd4_gate_layout_volt_material}c lists the material properties. The six strain components determined the strain contribution to the electric field gradient in Eqs.~(\ref{eq:S_matrix}) and (\ref{eq:EFG_sum}).

\subsubsection{Interface trap density}
\label{subsubsec:semiconductor}

Electrons trapped at Si/SiO$_2$ dangling bonds generate a local electric field that shifts the donor quadrupole splitting. Because the trapped charge varies between devices and cooldowns, we calibrated the interface trap density against the measured SET threshold voltage using the Semiconductor module.

The near-intrinsic $^{28}$Si model contained phosphorus-doped regions ($1\times10^{20}$~cm$^{-3}$) with ohmic contacts, including the SET source and drain, and boron-doped channel stoppers ($2\times10^{19}$~cm$^{-3}$) designed to suppress leakage between gates. We used an incomplete ionisation model \cite{Mohiyaddin2017COMSOL} with donor energy $\Delta E_D=45.6$~meV and degeneracy $g_D=2$ for phosphorus \cite{Jagannath1981P}, and acceptor energy $\Delta E_A=45$~meV and degeneracy $g_A=4$ for boron \cite{Chen1980B}. We represented the Sb$_2$ fluence of $5\times10^{11}$~cm$^{-2}$ (Fig.~\ref{fig:1}b) by a $^{123}$Sb concentration of $1\times10^{18}$~cm$^{-3}$ in a \SI{10}{\nano\meter}-deep region. A vacuum region surrounded the gates.

We modelled amphoteric dangling-bond traps with a U-shaped energy distribution \cite{Fussel1996,DoThanh1988},
\begin{equation}
	\label{eq:D_it}
	D_{it}(E) = D_{it,min}\left(1+a_Ce^{\frac{E-E_C}{E_{C0}}}+a_Ve^{\frac{E_V-E}{E_{V0}}}\right).
\end{equation}
Here $D_{it,min}$ sets the midgap trap density. The tails at the conduction- and valence-band edges ($E_C$ and $E_V$) have prefactors $a_C=a_V=10$ and decay energies $E_{C0}=E_{V0}=\SI{0.1}{\electronvolt}$. We assigned neutral hole traps between $E_V$ and midgap, and neutral electron traps between midgap and $E_C$.

We used the Semiconductor Equilibrium study with all ohmic contacts held at the same potential to obtain a stable estimate of the interface charge without modelling the SET current \cite{Mohiyaddin2017COMSOL,Mohiyaddin2014PhD}. We solved the nonlinear model in five stages using the quasi-Fermi formulation.
\begin{enumerate}
	\item We cooled the model in steps from \SI{300}{\kelvin} to \SI{20}{\kelvin}, where carriers were in the freeze-out regime \cite{Mohiyaddin2017COMSOL}. At each step we calculated electron and hole densities and the electric potential with near-zero interface trap density.
	\item Starting from the \SI{20}{\kelvin} solution at the near-zero interface trap density, we ramped the SET top gate (STG) and barrier gates (SB1 and SB2) together to \SI{1.5}{\volt}, holding all other gates at \SI{0}{\volt}. The SET island electron density plotted as a function of gate voltage showed a baseline threshold voltage of approximately \SI{0.3}{\volt} (Extended Data Fig.~\ref{fig:exd5_SET_turnon_measured+simulation}b).
	\item We took the solution from the gate sweep at the measured threshold voltage, $V_{\mathrm{STG}}=V_{\mathrm{SB1}}=V_{\mathrm{SB2}}=\SI{0.9}{\volt}$ (Extended Data Fig.~\ref{fig:exd5_SET_turnon_measured+simulation}a). Holding these voltages fixed, we increased $D_{it,min}$ in Eq.~(\ref{eq:D_it}) until all electrons in the SET island were trapped. The minimum interface trap density meeting this criterion was $6\times10^{11}$~cm$^{-2}$ (Extended Data Fig.~\ref{fig:exd5_SET_turnon_measured+simulation}c).
	\item We repeated the $V_{\mathrm{STG}}=V_{\mathrm{SB1}}=V_{\mathrm{SB2}}$ gate voltage sweep with the calibrated trap density and recovered the measured threshold of approximately \SI{0.9}{\volt} (Extended Data Fig.~\ref{fig:exd5_SET_turnon_measured+simulation}d).
	\item We set all gates to their operating voltages and simulated the negative interface charge density across the device. We sampled the interface charge density at intervals of \SI{5}{\nano\meter} in the implantation region, \SI{50}{\nano\meter} in the surrounding central \SI{1}{\micro\meter} region, \SI{100}{\nano\meter} in the rest of the central \SI{2}{\micro\meter} region (Extended Data Fig.~\ref{fig:exd5_SET_turnon_measured+simulation}e) and \SI{1}{\micro\meter} elsewhere. The extracted distribution of interface charges was used in the electrostatic model.
\end{enumerate}

\subsubsection{Electrostatics}

The Semiconductor Equilibrium model accumulated electrons beneath biased gates, even in regions isolated from an n-type ohmic contact. These floating charges produced spurious screening at the donors. We therefore used the Electrostatics module to calculate the potential and field with the operating gate voltages, the vacuum region and the interface charge density from Section~\ref{subsubsec:semiconductor}. We represented the two-dimensional electron gas beneath the top gate by three planes at the Si/SiO$_2$ interface. The source was voltage-biased, and the drain and SET island were grounded (Extended Data Fig.~\ref{fig:exd4_gate_layout_volt_material}b). Assigning the planes a nanometre-scale thickness had negligible effect.

We solved six stationary configurations. The first used the operating voltages and supplied the three electric field components for Eqs.~(\ref{eq:R_matrix}) and (\ref{eq:EFG_sum}). In each of the other five, we increased the voltage on one gate (SPL or DG1--DG4) by \SI{10}{\milli\volt}. At each point in the implantation volume, we divided the change in potential by this voltage increment to obtain the response to each gate.

\subsection{Donor localisation}

We estimated the position of the donor pair from its capacitive coupling to the gates and used the quadrupole splitting measurements to constrain individual donor locations. We extended the capacitive coupling localisation method in the Supplementary Information of ref.~\cite{asaadCoherentElectricalControl2020} to quadrupole splitting measurements, which uses a least-squares estimate to compare the measured data to simulated values at each point $\mathbf{r}=(z,x,y)$ in the implantation window.  In the expressions below, $\mathcal{N}$ normalises each probability density over the implantation window volume.

\paragraph{Capacitive coupling.}
Discontinuities in the SET Coulomb peaks form lines of constant donor-pair potential as the plunger-gate voltage $V_{\mathrm{SPL}}$ and a donor-gate voltage $V_g$ are varied (Extended Data Fig.~\ref{fig:exd6_measured_slopes}). For each donor gate $g\in\{\mathrm{DG1},\mathrm{DG2},\mathrm{DG3},\mathrm{DG4}\}$, we compared the absolute value of the measured slope $|s_g|=\lvert\Delta V_{\mathrm{SPL}}/\Delta V_g\rvert$ with the simulated ratio $\alpha_g/\alpha_{\mathrm{SPL}}$, where $\alpha_j(\mathbf{r})=\partial V(\mathbf{r})/\partial V_j$. The capacitive coupling probability density was calculated as
\begin{equation}
	P_C(\mathbf{r})=\mathcal{N}\exp\!\left[-\frac{1}{2}\sum_g\left(
	\frac{\alpha_g(\mathbf{r})/\alpha_{\mathrm{SPL}}(\mathbf{r})-|s_g|}{\sigma_g}\right)^2\right].
	\label{eq:prob_dist}
\end{equation}
Using Gaussian error propagation, a $1^\circ$ angular uncertainty in each manually fitted line gave a corresponding slope uncertainty
\begin{equation}
	\sigma_g=(1+s_g^2)\frac{\pi}{180}.
\end{equation}

\paragraph{Quadrupole splitting.}
For the strongly coupled donor ($\delta=s$), we obtained the mean first- and second-order quadrupole splittings from the NMR frequencies in Fig.~\ref{fig:3} using Eqs.~(\ref{equation:f_Q}) and (\ref{equation:f_Q_2nd}). For the weakly coupled donor ($\delta=w$), the two resolved adjacent transitions gave a single first-order quadrupole splitting. We compared each available quadrupole splitting with its simulated value using the probability densities
\begin{align}
	P_{fQ,1st}(\mathbf{r}) &= \mathcal{N}\exp\!\left[
	-\frac{1}{2}\left(\frac{f_Q^{sim}(\mathbf{r})-f_Q^\delta}{\sigma_{fQ}^\delta}\right)^2\right],
	\label{eq:prob_dist_fQ}\\
	P_{fQ,2nd}(\mathbf{r}) &= \mathcal{N}\exp\!\left[
	-\frac{1}{2}\left(\frac{f_{Q,2nd}^{sim}(\mathbf{r})-f_{Q,2nd}^\delta}{\sigma_{fQ,2nd}^\delta}\right)^2\right].
	\label{eq:prob_dist_fQ_2nd}
\end{align}
The simulated first-order quadrupole splitting varied by up to \SI{1}{\kilo\hertz} over \SI{0.5}{\nano\meter}, whereas the measured NMR linewidth for the strongly coupled donor was \SI{4.8}{\hertz}. To accommodate this spatial variation, we set uncertainty $\sigma_{fQ}^s=\SI{0.712}{\kilo\hertz}$, or 2\% of $f_Q^s=\SI{35.6328}{\kilo\hertz}$. For $f_{Q,2nd}^s=\SI{-32.4}{\hertz}$, we used the measured linewidth, $\sigma_{fQ,2nd}^s=\SI{4.8}{\hertz}$. The quadrupole splitting probability density for the strongly coupled donor was given by
\begin{equation}
	P_Q(\mathbf{r})=\mathcal{N}P_{fQ,1st}(\mathbf{r})P_{fQ,2nd}(\mathbf{r}).
	\label{eq:prob_dist_Q}
\end{equation}

The capacitive coupling constrained the donor pair in the $(z,x)$ plane, whereas the quadrupole splittings provided depth sensitivity along $y$ (Extended Data Fig.~\ref{fig:exd7_capacitive_quadupole_localisation}). The combined density
\begin{equation}
	P(\mathbf{r})=\mathcal{N}P_C(\mathbf{r})P_Q(\mathbf{r}),
	\label{eq:prob_dist_total}
\end{equation}
localised the strongly coupled donor within a region approximately $2\times10\times4$~nm in size (Extended Data Fig.~\ref{fig:exd8_combined_localisation}).

\setcounter{figure}{0}
\renewcommand{\figurename}{Extended Data Fig.}
\begin{figure*}[h!]
    \centering
    \includegraphics[scale=0.8]{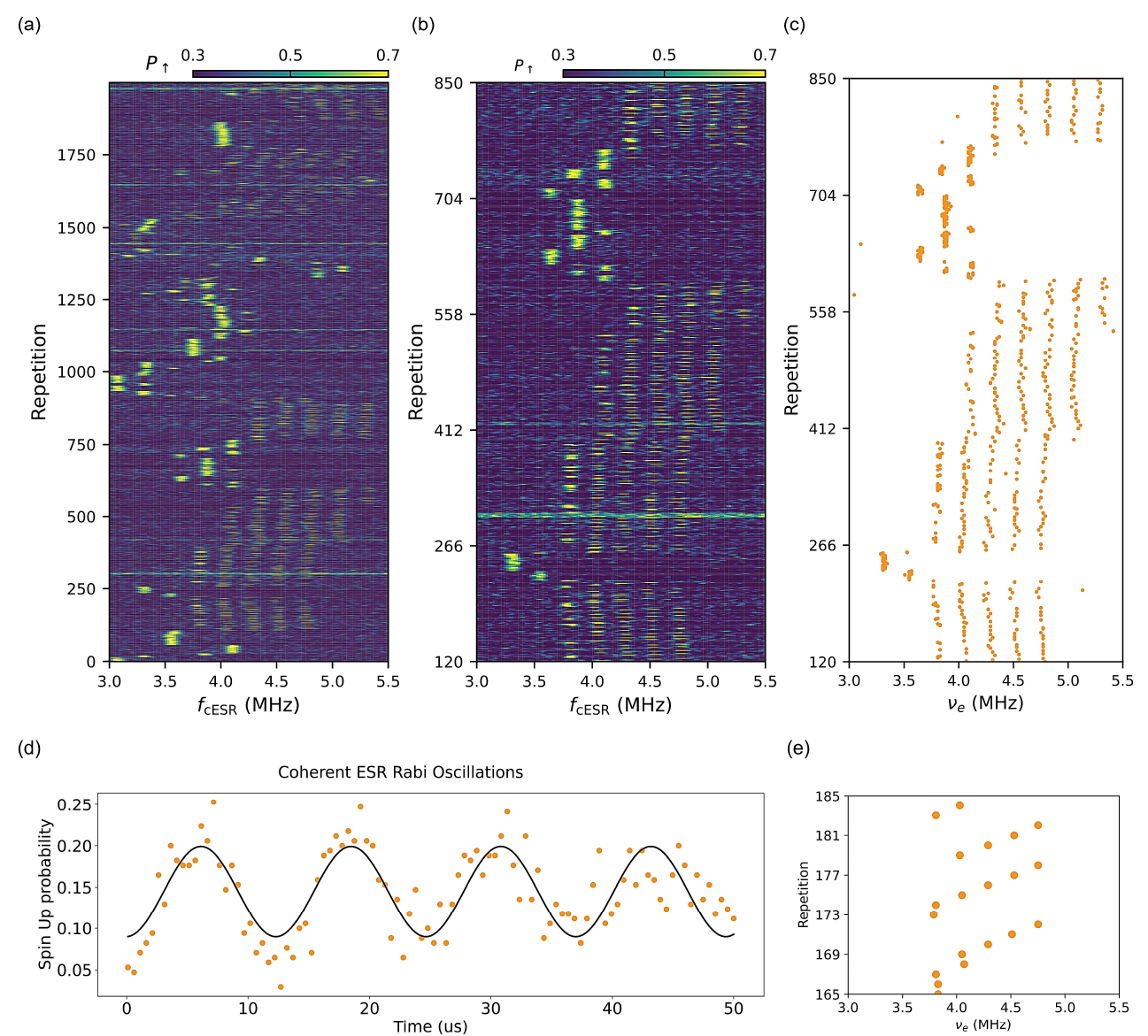}
    \caption{\textbf{Revealing the weakly hyperfine-coupled nucleus via coherent electron spin resonance.} (\textbf{a}) The raw data obtained after performing an ESR frequency scan where the pulse sequence used are depicted in figure 2c in the main text. (\textbf{b}) Cropped data of (a) of repetitions 120 to 850 which are labelled repetition 0 to 730 in figure 2e in the main text. (\textbf{c}) Extracted value of $\nu_e$ from (b), where $\nu_e$ is determined by applying a gaussian filter to the ESR data of a single repetition, and taking the peak of the smoothed curve.(\textbf{d}) Calibration of a ESR $\pi$-pulse with an electron Rabi experiment measuring a $\pi$-time of \SI{6.3}{\micro\second}. (\textbf{e}) A zoomed in section of (c), showing the ESR resonance laddering up as a result of the SHIFT operation.}    
    \label{fig:exd_cESR_Rabi}
\end{figure*}

\newpage
\begin{figure*}[h!]
    \centering
    \includegraphics[scale=0.8]{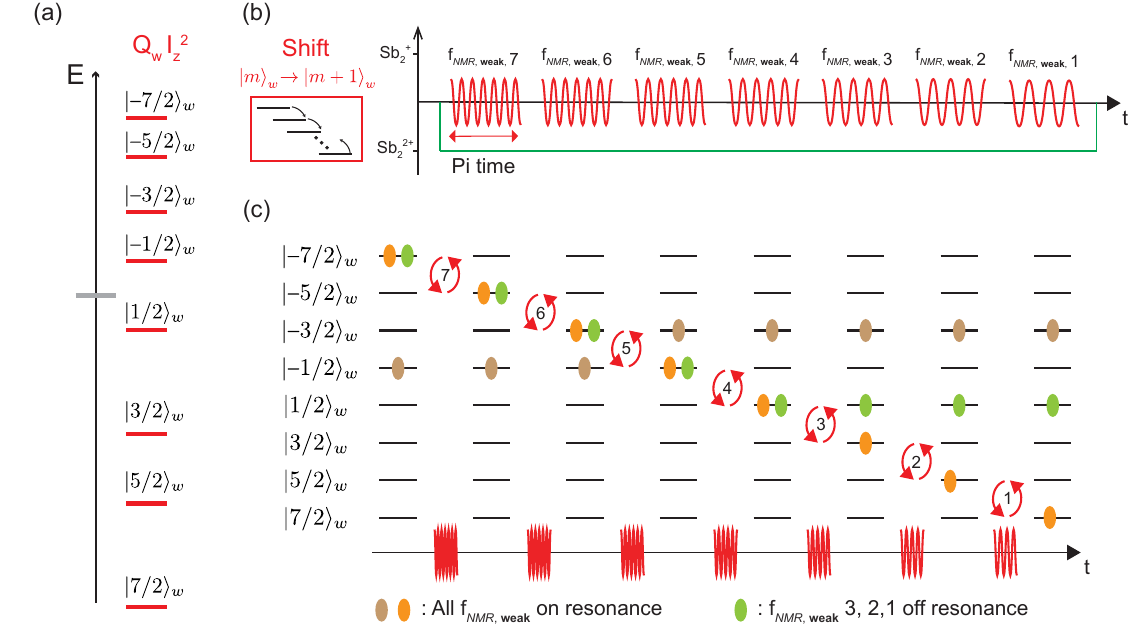}
    \caption{\textbf{Experiment realisation of the SHIFT operation.} A schematic of the SHIFT operation performed prior to the coherent ESR scan to capture finer details of the weakly coupled Sb donor. (\textbf{A}) Energy diagram corresponding to the weakly coupled Sb. The energy difference of the state $\ket{7/2}_w$ and $\ket{5/2}_w$ corresponds to $f_{NMR, weak}7$, the difference between states 
    $\ket{5/2}_w$ and $\ket{3/2}_w$ corresponds to $f_{NMR, weak}6$ and so on. (\textbf{B}) Pulse sequence of the SHIFT operation consists of 7 sequential NMR $\pi$-pulses corresponding to the 7 NMR frequencies of $n_w$. (\textbf{C}) Schematic representing the time evolution of different initial states under the SHIFT operation. Brown: spin state initially in $\ket{1/2}_w$. Orange: spin state initially in $\ket{7/2}_w$. Green: spin state initially in $\ket{7/2}_w$ but the three lowest NMR frequencies are miscalibrated.}
    \label{fig:exd_SHIFT}
\end{figure*}

\clearpage
\begin{figure*}[h!]
    \centering
    \includegraphics[width=1\textwidth]{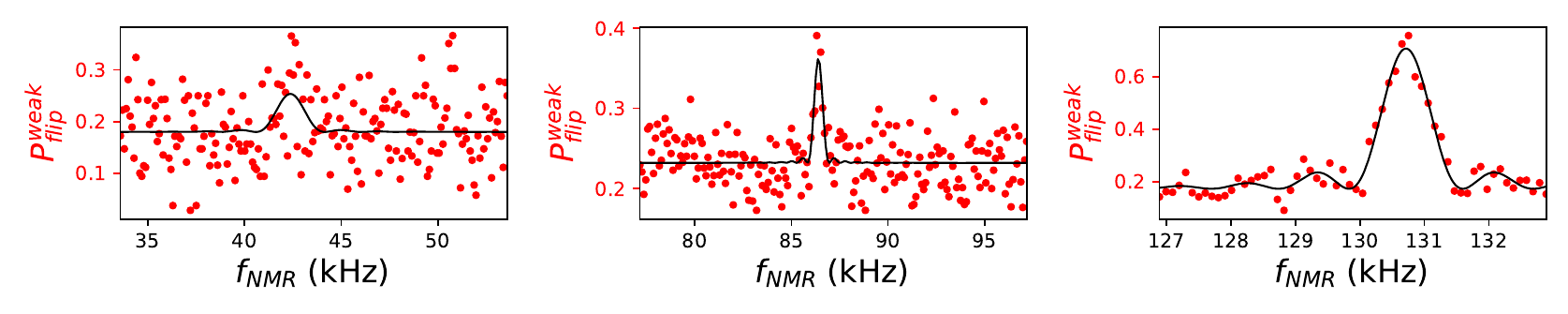}
    \caption{\textbf{NMR Spectrum of the weakly coupled Sb.} Left to right: NMR frequencies of the $\ket{3/2}_w \leftrightarrow \ket{1/2}_w$ transition, the $\ket{3/2}_w \leftrightarrow \ket{5/2}_w$, and the $\ket{7/2}_w \leftrightarrow \ket{5/2}_w$ NMR transition.}  
    \label{fig:exd_NMR_weak_3rd}
\end{figure*}

\newpage
\begin{figure*}[h!]
    \centering
    \includegraphics[scale=1]{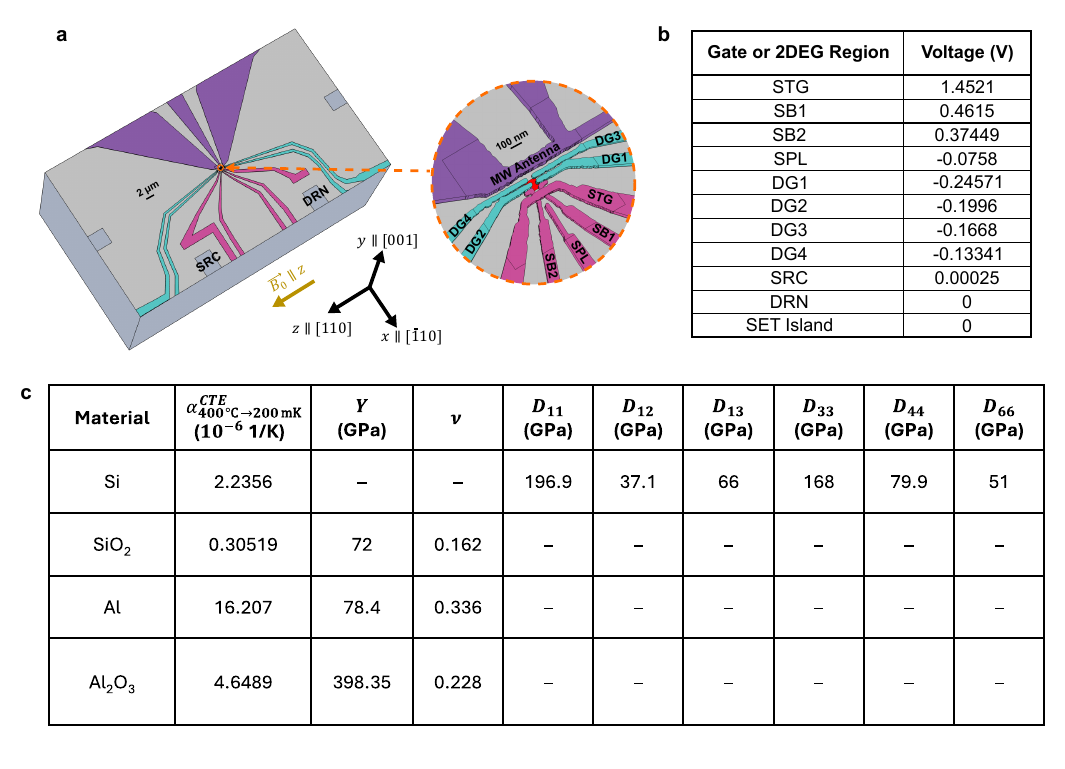}
    \caption{\textbf{Gate layout, experimental gate voltages and material properties used in COMSOL simulations.} \textbf{a,} A general $\SI{70}{\micro\meter} \times \SI{40}{\micro\meter}\times \SI{30}{\micro\meter}$ region of the silicon-based device geometry was simulated with the innermost $\SI{1}{\micro\meter} \times \SI{1}{\micro\meter}$ region representing the actual fabricated gate layout around the $\SI{100}{\nano\meter} \times \SI{90}{\nano\meter}$ implantation window (red). The Si device contains a $\SI{7.5}{\nano\meter}$ high-quality dry thermally grown oxide (grey) with three layers of aluminium gates coated in $\SI{2}{\nano\meter}$ Al$_2$O$_3$. The barrier gates (SB1 and SB2) and back donor gates (DG3 and DG4) are $\SI{30}{\nano\meter}$ thick, the plunger gate (SPL), top gate (STG) and front donor gates (DG1 and DG2) are $\SI{50}{\nano\meter}$ thick and the microwave (MW) antenna is $\SI{80}{\nano\meter}$ thick.  Ohmic contacts, including the source (SRC) and drain (DRN), are positioned above phosphorous-doped regions in the Semiconductor model. A vacuum block encasing the gates was added to the device geometry for the Semiconductor and Electrostatics simulations. \textbf{b,} Operating voltages used in the device. \textbf{c,} Material properties used in simulations. Secant of thermal expansion coefficients, $\alpha^{CTE}_{T_{1}\rightarrow T_{2}}$, for Si (\cite{Swenson1983}, \cite{White1997}), SiO$_2$ \cite{Hahn1972}, Al \cite{Nix1941} and Al$_2$O$_3$ \cite{White1997} for the $\SI{400}{\degreeCelsius}$ to $\SI{200}{\milli\kelvin}$ temperature range.  At $\SI{200}{\milli\kelvin}$: Young's modulus, $Y$, and Poisson ratio, $\nu$, for SiO$_2$ \cite{Coelho2013SiO2}, Al \cite{Ledbetter1983Al} and Al$_2$O$_3$ \cite{COMSOLmatgen2023}, as well as elasticity matrix, $D$, for Si (110) \cite{Liu2021Si}.  The elasticity matrix components provided in \cite{Liu2021Si} are for Si (100), thus an additional 45\textdegree{} tensor rotation \cite{Helbig1994} was required to extract the correct components for Si (110). Axis 1 corresponds to $z \parallel [110]$, axis 2 is $x \parallel [\bar{1}10]$ and axis 3 is $y \parallel [001]$.}
    \label{fig:exd4_gate_layout_volt_material}
\end{figure*}

\newpage
\begin{figure*}[h!]
    \centering
    \includegraphics[scale=1]{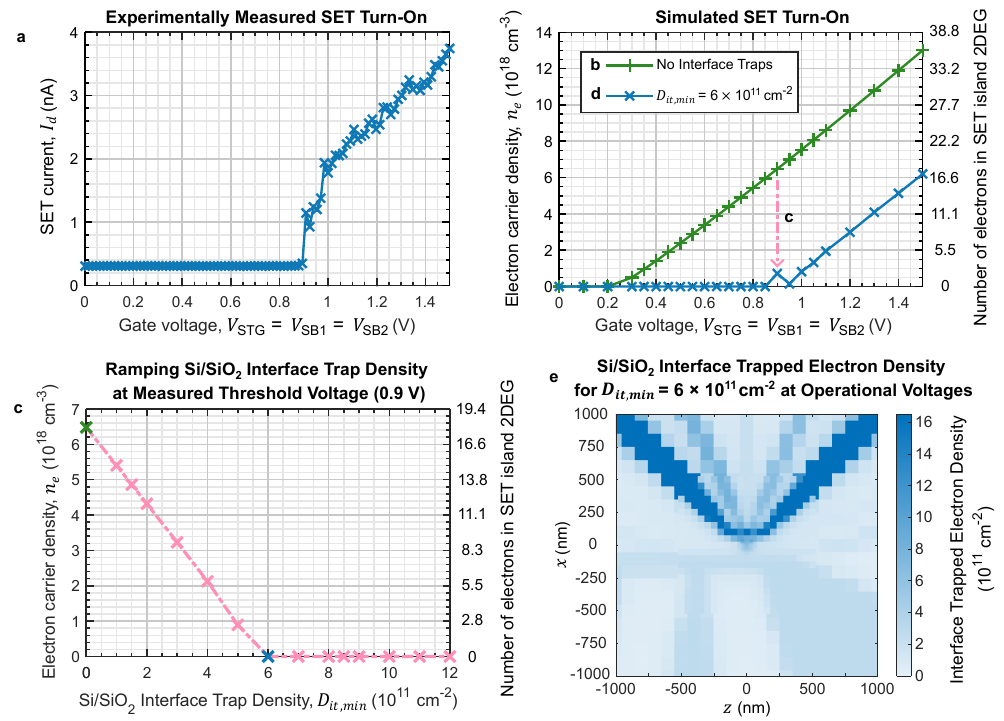}
    \caption{\textbf{Measurement and simulation of SET turn-on characteristics to estimate the negative Si/SiO$_2$ interface charges in the measured device.} \textbf{a,} Experimentally measured SET turn-on current curve with a $\SI{0.893}{\volt}$ threshold voltage. \textbf{b,} The SET turn-on characteristics were first simulated with no Si/SiO$_2$ interface traps present to find the threshold voltage for a near-intrinsic $^{28}$Si device.  The top gate and barrier gate voltages $V_\text{STG}=V_\text{SB1}=V_\text{SB2}$ were ramped and the electron carrier density, $n_e$, in the SET island at a $\SI{1}{\nano\meter}$ depth below the Si/SiO$_2$ interface was monitored to find the threshold voltage. The right-hand vertical axis shows the equivalent number of electrons in the $2.769\times 10^{-11}$ cm$^2$ SET island area, assuming a $\SI{1}{\nano\meter}$ thick 2DEG.  Since the simulated ${\sim}\SI{0.3}{\volt}$ threshold voltage did not match the measured ${\sim}\SI{0.9}{\volt}$, Si/SiO$_2$ interface traps needed to be incorporated in the simulation to produce the correct threshold voltage. During the ramping of top and barrier gate voltages, electrons would become trapped in the Si/SiO$_2$ dangling bonds at the interface, delaying the flow of current between the source and drain and thus increasing the SET threshold voltage.  \textbf{c,} A range of Si/SiO$_2$ interface trap densities ($D_{it,min}$ from Eq.~(\ref{eq:D_it})) was swept with $V_\text{STG}=V_\text{SB1}=V_\text{SB2}=\SI{0.9}{\volt}$ to determine the correct $D_{it,min}$ for a $\SI{0.9}{\volt}$ threshold voltage. \textbf{d,} A Si/SiO$_2$ interface trap density of $D_{it,min} = 6\times 10^{11}$ cm$^{-2}$ shifted the simulated SET threshold voltage to the measured ${\sim}\SI{0.9}{\volt}$ value. \textbf{e,} Plot of the Si/SiO$_2$ interface trapped electron density in the central $\SI{2}{\micro\meter}$ region of the device for $D_{it,min} = 6\times 10^{11}$ cm$^{-2}$ and operational voltages. The Si/SiO$_2$ interface trapped electron density and corresponding negative Si/SiO$_2$ interface charge density was extracted for the full $\SI{70}{\micro\meter} \times \SI{40}{\micro\meter}$ device.}\label{fig:exd5_SET_turnon_measured+simulation}
\end{figure*}
\newpage 

\begin{figure*}[h!]
    \centering
    \includegraphics[scale=0.8]{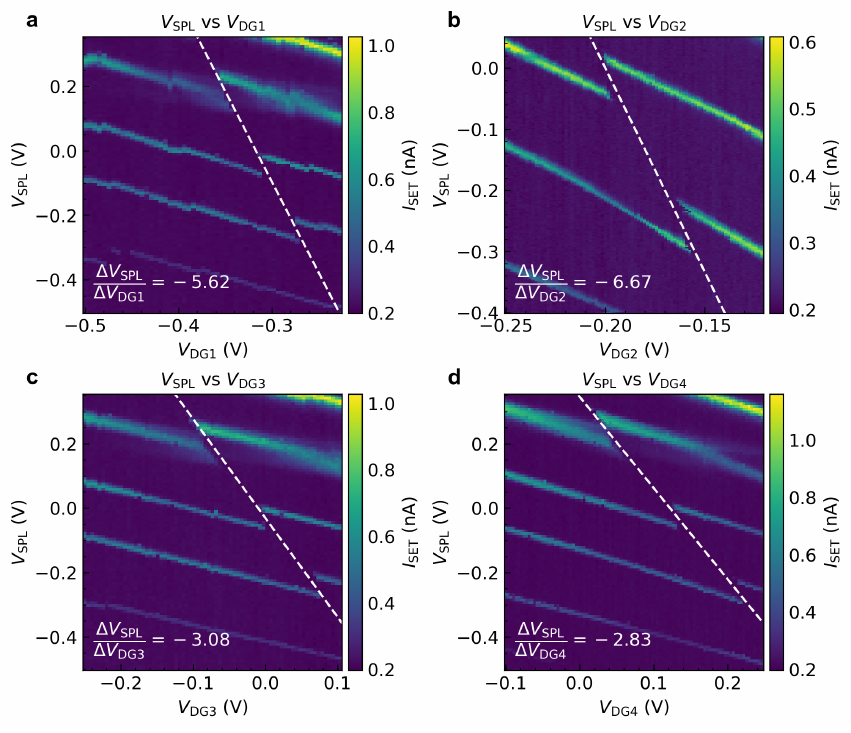}
    \caption{\textbf{SET current as a function of plunger and donor gate voltages.} \textbf{a-d,} Each of the plots have the plunger gate (SPL) voltage varied on the vertical axis and the donor gate voltages DG1 (\textbf{a}), DG2 (\textbf{b}), DG3 (\textbf{c}) and DG4 (\textbf{d}) varied along the horizontal axis.  The dotted lines indicate an iso-potential line for the measured coupled donor system, which runs along the discrete breaks between Coloumb peaks (high current lines).  These breaks indicate an ionised donor system on the low-voltage side and an electron coupled to the two donors on the high-voltage side.  The slope of the dotted lines, $\frac{\Delta V_{\text{SPL}}}{\Delta V_\text{{DG}}}$, written in the bottom-left corner of each plot relates to the capacitive coupling of the donor system to each gate in the pair.}
    \label{fig:exd6_measured_slopes}
\end{figure*}

\newpage
\begin{figure*}[h!]
    \centering
    \includegraphics[scale=1]{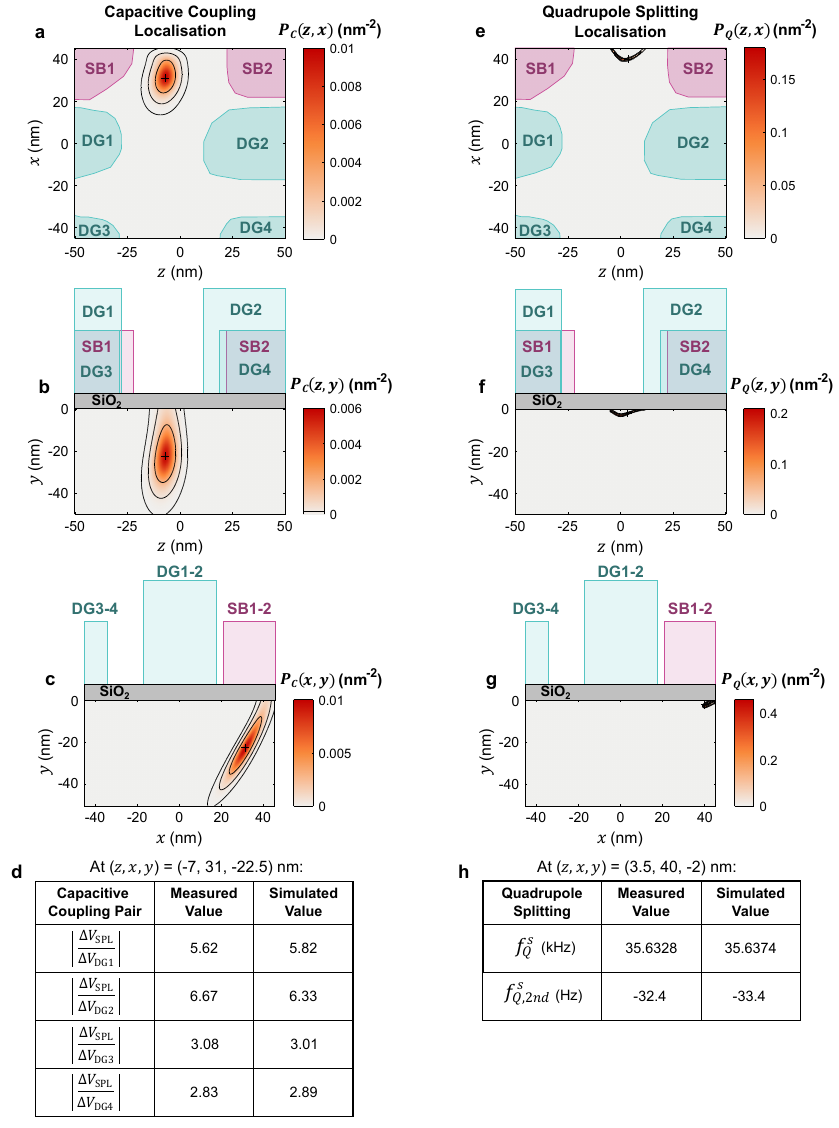}
    \caption{\textbf{Capacitive coupling localisation of the Sb-Sb donor system and quadrupole splitting localisation of the strongly coupled $^{123}$Sb donor.}  \textbf{a-d,} Donor localisation achieved by comparing the measured capacitive coupling between the Sb-Sb donor system and gate pairs to simulated coupling strengths.  To form 2D plots of the probability distribution, $P_{C}(z,x,y)$, in Eq.~(\ref{eq:prob_dist}), $P_{C}(z,x,y)$ is integrated over each of the three coordinate axes to produce $P_{C}(z,x) = \int P_{C}(z,x,y) dy$ (\textbf{a}), $P_{C}(z,y) = \int P_{C}(z,x,y) dx$ (\textbf{b}) and $P_{C}(x,y) = \int P_{C}(z,x,y) dz$ (\textbf{c}).  The contours in each plot correspond to $68.27\%$, $95.45\%$ and $99.73\%$ confidence regions and the "+" marker indicates the position $(z,x,y) = (-7, 31, -22.5)$~nm where the simulated donor-gate coupling best matches the measured values (\textbf{d}). \textbf{e-h,} Donor localisation achieved by comparing experimentally measured first and second order quadrupole splitting of the strongly coupled $^{123}$Sb donor to simulated values. The 2D plots are formed by integrating $P_Q(z,x,y)$ from Eq.~(\ref{eq:prob_dist_Q}) over each of the three coordinate axes to produce $P_Q(z,x) = \int P_Q(z,x,y) dy$ (\textbf{e}), $P_Q(z,y) = \int P_Q(z,x,y) dx$ (\textbf{f}) and $P_Q(x,y) = \int P_Q(z,x,y) dz$ (\textbf{g}).  The contours in each plot correspond to $68.27\%$, $95.45\%$ and $99.73\%$ confidence regions and the "+" marker indicates the position $(z,x,y) = (3.5, 40, -2)$~nm where the simulated first and second order quadrupole splitting best match the respective measured values, $f_Q^s$ and $f_{Q,2nd}^s$, for the strongly coupled $^{123}$Sb donor (\textbf{h}).}
    \label{fig:exd7_capacitive_quadupole_localisation}
\end{figure*}

\newpage
\begin{figure*}[h!]
    \centering
    \includegraphics[scale=1]{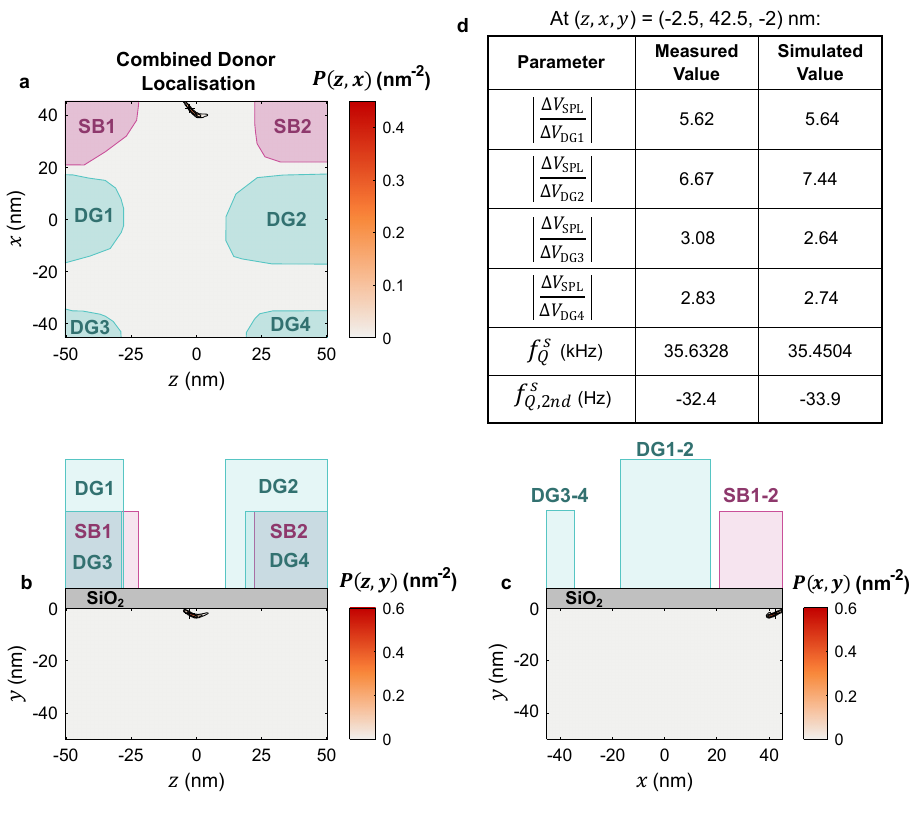}
    \caption{\textbf{Combined strongly coupled donor localisation achieved using both capacitive donor-gate coupling and quadrupole splitting values.}  \textbf{a-c,} The 2D plots are formed by integrating $P(z,x,y)$ from Eq.~(\ref{eq:prob_dist_total}) over each of the three coordinate axes to produce $P(z,x) = \int P(z,x,y) dy$ (\textbf{a}), $P(z,y) = \int P(z,x,y) dx$ (\textbf{b}) and $P(x,y) = \int P(z,x,y) dz$ (\textbf{c}).  The contours in each plot correspond to $68.27\%$, $95.45\%$ and $99.73\%$ confidence regions and the "+" marker indicates the position $(z,x,y) = (-2.5, 42.5, -2)$~nm where the simulated capacitive coupling, first and second order quadrupole splitting best match the respective measured values for the strongly coupled $^{123}$Sb donor. \textbf{d,} Three simulated capacitive coupling values, $\abs{\frac{\Delta V_{\text{SPL}}}{\Delta V_{\text{DG{1,2,4}}}}}$, at $(z,x,y) = (-2.5, 42.5, -2)$~nm fall within $\sigma_{\text{DG}}$ (or $\pm1^{\circ}$ uncertainty) of the measured values obtained from the hand-drawn capacitive coupling slopes in Extended Data Fig. \ref{fig:exd6_measured_slopes} and $\abs{\frac{\Delta V_{\text{SPL}}}{\Delta V_{\text{DG3}}}}$ falls within $2.5\sigma_{\text{DG}}$ (or $\pm2.5^{\circ}$ uncertainty).  The simulated quadrupole splitting values are well within the confidence interval of their experimentally measured values.}
    \label{fig:exd8_combined_localisation}
\end{figure*}
\newpage

\end{document}